\documentclass[aps,pra,10pt,twocolumn,groupedaddress,nofootinbib,floatfix]{revtex4-2}
\usepackage{amsmath,amssymb,bm}
\usepackage{graphicx}
\usepackage{microtype}
\usepackage[colorlinks=true,linkcolor=blue,citecolor=blue,urlcolor=blue]{hyperref}

\newcommand{\avg}[1]{\langle #1\rangle}
\newcommand{\rv}{\vec r}
\newcommand{\pv}{\vec p}
\newcommand{\sv}{\vec\sigma}
\newcommand{\nuo}{\nu_{01}}
\newcommand{\nut}{\nu_{12}}
\newcommand{\nus}{\nu_{02}}
\allowdisplaybreaks[1]

\begin{document}

\title{Helium fine structure through order \texorpdfstring{$m\alpha^8$}{m alpha8} and the fine-structure constant}
\author{Andrzej Maro\'n}
\author{Krzysztof Pachucki}
\affiliation{Faculty of Physics, University of Warsaw, Pasteura 5, 02-093 Warsaw, Poland}
\date{December 31, 2026}

\begin{abstract}
We calculate the fine structure of the $2\,^3P$ level of $^4$He in the framework of nonrelativistic quantum electrodynamics including all effects of order $m\alpha^8$, which until now had only been estimated and which limited the
accuracy of the theory. This was made possible by a computer program that generates the effective operators from the Foldy--Wouthuysen Hamiltonian. The new correction amounts to $3.91(1)$~kHz for the
interval between the levels with $J=0$ and 1 and to $-1.73(1)$~kHz for that between $J=1$ and 2. All lower orders were recalculated, and three of the published contributions change. The
new theoretical intervals are 29\,616\,955.12(3) and 2\,291\,176.60(3)~kHz. Their uncertainty is reduced by a factor of more than 50, and they agree with the most precise measurements within 1.5 and 0.2 standard deviations. From the sum of the two intervals we obtain the
fine-structure constant $\alpha^{-1}=137.035\,999\,41(15)$.
\end{abstract}

\maketitle

%======================================================================
\section{Introduction}
%======================================================================

The $2\,^3P$ level of helium is split by relativistic effects into three levels with the total angular momentum $J=0$, 1 and 2. In 1964 Schwartz
pointed out that this fine structure can be used to determine the fine-structure constant $\alpha$~\cite{Schwartz1964}. The splitting of
32~GHz is proportional to $\alpha^2$ times the Rydberg frequency, the levels are about sixty times narrower than the $2P$ levels of hydrogen, and
the size of the nucleus plays almost no role. The price is that one needs a theory of the two-electron atom that matches the accuracy of the measurements.

On the experimental side this accuracy has recently improved by an order of magnitude. With the method of frequency-offset separated oscillatory
fields the group at York University measured the interval between $J=1$ and 2, 2.3~GHz, with an uncertainty of 25~Hz~\cite{Kato2018}, and that
between $J=0$ and 1, 29.6~GHz, with an uncertainty of 60~Hz~\cite{Heydari2024}. The latter corresponds to a relative accuracy of $1.0\times10^{-9}$
for $\alpha$. Earlier measurements reached uncertainties between 0.1 and
1~kHz~\cite{George2001,Zelevinsky2005,Borbely2009,Smiciklas2010,Feng2015,Zheng2017}. Their results do not all agree with each other, and some of them are
affected by the interference of neighboring resonances~\cite{Marsman2015}.

The theory rests on an expansion of the energy in powers of $\alpha$. Its foundation was laid by Douglas and Kroll, who derived the effective operators
of order $m\alpha^6$~\cite{DK1974}. The numerical evaluation of this correction, the nuclear recoil and the logarithmic part of the next order were
the subject of a long series of papers~\cite{Zhang1996,ZYD1996,PS2000,PS2002,Drake2002,PS2003}. Pachucki and Yerokhin completed the $m\alpha^7$
correction and recalculated all other terms~\cite{P2006,PY2009,PY2010}, which removed a long-standing disagreement with the measurements. Since then
the accuracy of the theory has been limited by the next order, $m\alpha^8$, whose magnitude was estimated as 1.7~kHz by scaling the $m\alpha^6$
correction with $(Z\alpha)^2$~\cite{PY2011,PY2011b}. This is almost thirty times the uncertainty of the best measurement, and it restricts the accuracy of the value of
$\alpha$ obtained from helium to $2.7\times10^{-8}$.

In this work we calculate the $m\alpha^8$ correction. The main obstacle has been the number of the effective operators, which grows rapidly with the order in $\alpha$. We overcame it
with a generator of such operators, a computer program developed by one of us (A.~M.) that derives them from the Foldy--Wouthuysen (FW) Hamiltonian~\cite{FW1950} without manual intermediate steps. For the larger interval the correction amounts to 3.9~kHz, more than twice the
estimate.

At the accuracy that can now be reached all lower orders have to be known to a few hundredths of a kilohertz, and we have therefore recalculated them. The results confirm the published
ones with three exceptions. The published $m\alpha^7$ correction proportional to the anomalous magnetic moment of the electron omits a
contact interaction between the electrons; including it lowers the larger interval by 1.36~kHz. Furthermore, we obtain a different value for the effect of the
mass polarization on the second-order recoil correction, which changes the two intervals by $0.12(1)$ and $-0.32(1)$~kHz. Finally, our value for the contribution of the $^3P$ intermediate states at order $m\alpha^6$ lowers the larger interval by another 0.09~kHz. With all corrections included, theory and experiment differ by 0.10(7)~kHz for the larger interval and by 0.01(4)~kHz for the smaller one.

Section~\ref{sec:method} introduces the effective Hamiltonian and the operator generator. The corrections through order $m\alpha^7$, including the recoil, are discussed in Sec.~\ref{sec:low}. The
$m\alpha^8$ correction consists of the exchange of photons between the electrons, Sec.~\ref{sec:ex}, and of radiative corrections, Sec.~\ref{sec:rad}. After
the remaining small effects, Sec.~\ref{sec:small}, we compare the theory with the measurements and determine $\alpha$, Sec.~\ref{sec:results}. Numerical methods
and explicit operators are given in the Appendices.

%======================================================================
\section{Nonrelativistic QED}\label{sec:method}
%======================================================================

\subsection{\texorpdfstring{Expansion in powers of $\alpha$}{Expansion in powers of alpha}}

We use natural units and denote the masses of the electron and of the nucleus by $m$ and $M$. The fine structure is described by the two intervals
\begin{equation}
\begin{aligned}
\nuo&=E(2\,^3P_0)-E(2\,^3P_1),\\
\nut&=E(2\,^3P_1)-E(2\,^3P_2),
\end{aligned}
\label{eq:nu}
\end{equation}
and we write $\nus=\nuo+\nut$ for their sum. In zeroth order the atom obeys the Schr\"odinger equation with the Hamiltonian
\begin{equation}
H_0=\frac{p_1^2+p_2^2}{2m}+\frac{(\pv_1+\pv_2)^2}{2M}-\frac{Z\alpha}{r_1}-\frac{Z\alpha}{r_2}+\frac{\alpha}{r},
\label{eq:H0}
\end{equation}
where $\rv=\rv_1-\rv_2$. The eigenvalue $E_0$ and the wave function $\phi$ of the $2\,^3P$ state are calculated with high precision by a variational method
(Appendix~\ref{app:num}). 

The calculation is carried out in the framework of nonrelativistic quantum electrodynamics (NRQED)~\cite{CL1986,P2005}. All corrections are expressed by effective operators, which form the Hamiltonian
\begin{equation}
H_{\rm eff}=H_0+H^{(4)}+H^{(5)}+H^{(6)}+H^{(7)}+H^{(8)}+\dots,
\label{eq:Heff}
\end{equation}
where $H^{(n)}$ is of order $m\alpha^n$. The energy follows from perturbation theory. We denote the expectation value with $\phi$ by $\avg{\dots}$ and the reduced Green function by $G'=1/(E_0-H_0)'$. Then
\begin{equation}
\begin{aligned}
E^{(4)}&=\avg{H^{(4)}},\qquad E^{(5)}=\avg{H^{(5)}},\\
E^{(6)}&=\avg{H^{(6)}}+\avg{H^{(4)}\,G'H^{(4)}},\\
E^{(7)}&=\avg{H^{(7)}}+2\,\avg{H^{(4)}\,G'H^{(5)}},\\
E^{(8)}&=\avg{H^{(8)}}+2\,\avg{H^{(4)}\,G'H^{(6)}}+\avg{H^{(5)}\,G'H^{(5)}}\\
&\quad+\avg{H^{(4)}\,G'\big(H^{(4)}-\avg{H^{(4)}}\big)\,G'H^{(4)}}.
\end{aligned}
\label{eq:Eexp}
\end{equation}
Only photons with energies comparable with the excitation energies of the atom cannot be described by such operators. Their contribution is added to $E^{(7)}$ and $E^{(8)}$. The nuclear charge $Z=2$ is kept in the
formulas, but it is not used as an expansion parameter. Beginning with the order $m\alpha^7$, the coefficients of the expansion depend also on $\ln\alpha$.

\begin{table}[t]
\caption{Contributions to the fine structure and the sections in which they are discussed. $H_{\rm fs}$ is the spin-dependent part of the Breit interaction, Eq.~(\ref{eq:Hfs}), $H^{(4)}$ the complete Breit
Hamiltonian, and $a_e$ the anomalous magnetic moment of the electron.}
\label{tab:orders}
\begin{ruledtabular}
\begin{tabular}{lll}
Order & Contribution & Section\\
\colrule
$m\alpha^4$ & Breit interaction $H_{\rm fs}$ & \ref{sec:a4}\\
\colrule
$m\alpha^5$ & $a_e$ in $H_{\rm fs}$ & \ref{sec:a4}\\
\colrule
$m\alpha^6$ & Douglas--Kroll operators & \ref{sec:a6}\\
 & $H^{(4)}$ in second order & \ref{sec:a6}\\
\colrule
$m\alpha^7$ & Exchange of two photons & \ref{sec:a7}\\
 & One radiative loop & \ref{sec:a7}\\
 & $a_e$ in the terms of order $m\alpha^6$ & \ref{sec:a7}, \ref{sec:contact}\\
 & Photons with $k\sim m\alpha^2$ & \ref{sec:a7}\\
\colrule
$m\alpha^8$ & Field of the nucleus, $H_{00}$ & \ref{sec:heff}\\
 & One photon, $H_{10}$ & \ref{sec:heff}\\
 & Two photons, $H_{21}$, $H_{22}$, $H_{20}$ & \ref{sec:heff}\\
 & Three photons, $H_{32}$ & \ref{sec:heff}\\
 & Three photons with $k\sim m$, $H_{\rm H}$ & \ref{sec:hard}\\
 & One radiative loop & \ref{sec:rad1}\\
 & Two radiative loops & \ref{sec:rad2}\\
\colrule
$m\alpha^9$ & Squared logarithms & \ref{sec:a9}\\
\colrule
Nucleus & Recoil through order $m\alpha^7$ & \ref{sec:a4}, \ref{sec:a6}, \ref{sec:recoil7}\\
 & Finite size & \ref{sec:size}\\
\end{tabular}
\end{ruledtabular}
\end{table}

The role of a photon depends on its momentum $k$, and three ranges have to be distinguished. Photons with $k\sim m\alpha$, which is the momentum of the
electrons in the atom, have energies that exceed the excitation energies of the atom by a factor of about $1/\alpha$. Their exchange is nearly instantaneous.
The electrons are described by the Foldy--Wouthuysen Hamiltonian, and the effective operators follow from an expansion in the electron momenta and in the ratio of the atomic energies to the photon
energy. Photons with $k\sim m\alpha^2$ have a wavelength much larger than the atom, but their energy is comparable with its excitation energies. For the fine structure they give a
relativistic correction to the Bethe logarithm. For $k\sim m$, finally, the electrons are relativistic between the interactions. On the scale of the atom such a
process takes place at a single point. It is represented by a contact interaction, whose coefficient is determined by matching with the scattering amplitude of free particles
at small momenta. The contributions of the individual ranges diverge. We use dimensional regularization throughout, that is, the integrals and the spin matrices are taken in $d=3-2\epsilon$ dimensions. The divergences then appear as poles in $\epsilon$, which cancel in the sum of the three ranges.
Table~\ref{tab:orders} gives an overview of all contributions.

\subsection{Contact interactions}

Contact interactions appear at several points in this work, and we collect here what is needed to evaluate them. The wave function $\phi$ is antisymmetric in
$\rv_1$ and $\rv_2$ and vanishes linearly for $r\to0$. A contact interaction between the electrons therefore contains two derivatives. For the fine
structure there are only two possibilities, a spin--orbit and a tensor interaction,
\begin{equation}
i\sv_1\!\cdot\big(\pv_1\times\delta^3(r)\,\pv_1\big),\qquad(\sv_1\!\cdot\!\nabla)(\sv_2\!\cdot\!\nabla)\,\delta^3(r).
\label{eq:cee}
\end{equation}
In the first one, one momentum operator stands on each side of the delta function; in the second one the derivatives act on the delta function only. Between triplet
states the spin and the momentum of the other electron can be used as well. The corresponding interactions with the nucleus are
\begin{equation}
\sum_a\delta^3(r_a),\qquad\sum_ai\sv_a\!\cdot\big(\pv_a\times\delta^3(r_a)\,\pv_a\big).
\label{eq:ceN}
\end{equation}
The first of them does not depend on the spins. It influences the fine structure in second order, in combination with the spin-dependent interaction
$H_{\rm fs}$ of Eq.~(\ref{eq:Hfs}). Table~\ref{tab:contact} shows how much the four interactions contribute to the intervals if their
coefficients are equal to one. All contact terms given below can be converted to frequencies with this table. The numbers also illustrate a general rule: in first
order every spin--orbit interaction contributes twice as much to $\nut$ as to $\nuo$, and every tensor interaction $-\frac25$ times as much.

\begin{table}[t]
\caption{Contributions of the four types of contact interactions, between an electron and the nucleus, Eq.~(\ref{eq:ceN}), and between the electrons, Eq.~(\ref{eq:cee}), with unit coefficients ($m=1$), for an infinitely heavy nucleus. The first one
contributes only in second order together with the Breit interaction $H_{\rm fs}$, Eq.~(\ref{eq:Hfs}) with $a_e=0$; the values are $2\,\langle H_{\rm fs}\,(E_0-H_0)'^{-1}\sum_a\delta^3(r_a)\rangle$. The other three contribute in first order. All values are in units of $m\alpha^5$, which corresponds to $2R_\infty c\,\alpha^3=2.556\,83\times10^6$~kHz; the powers of $\alpha$ in an interaction belong to its coefficient. All digits shown are significant.}
\label{tab:contact}
\begin{ruledtabular}
\begin{tabular}{lrr}
Type of interaction & $\nuo$ & $\nut$\\
\colrule
Nucleus, spin-independent, with $H_{\rm fs}$ & $0.013\,85$ & $-0.014\,27$\\
Nucleus, spin--orbit & $0.041\,468$ & $0.082\,935$\\
Electrons, spin--orbit & $0.005\,520$ & $0.011\,041$\\
Electrons, tensor & $-0.057\,800$ & $0.023\,120$\\
\end{tabular}
\end{ruledtabular}
\end{table}

\subsection{Generator of effective operators}\label{sec:gen}

At order $m\alpha^7$ the exchange of one and two photons with $k\sim m\alpha$ alone leads to 4046 time-ordered diagrams that depend on the spins of the electrons, and at order $m\alpha^8$ their number is about ten times
larger. Operators of this complexity can no longer be derived reliably by hand. The results of this work were made possible by a generator of effective operators, a program that is being developed by one of
us (A.~M.) for systems of two and more particles. Its input is the FW Hamiltonian of the particles or, for photons with $k\sim m$, the Feynman rules. No diagram and no effective operator is entered by hand.
The derivation consists of four steps.

(i)~Every term of the Hamiltonian is expanded into products of momenta, spins and fields, and each product is assigned its power of $\alpha$. (ii)~From these vertices the program constructs all time-ordered diagrams of the required
order, including those in which the Breit interaction acts while a photon is in flight. (iii)~The energy denominators are expanded in the ratio of the atomic energies to the photon energy. The factors $H_0-E_0$ that
appear in this expansion are moved with commutators to the wave functions, where they give zero. (iv)~The products of spin matrices are reduced, the integrals over the photon momenta are calculated analytically in $d=3-2\epsilon$ dimensions, and identical
structures are added. The result is the list of the effective operators with their coefficients.

In this work the generator served three purposes. First, it derived the interaction between the electrons at order $m\alpha^7$ in all three ranges of the photon momentum, the recoil correction of this order, and those
terms of order $m\alpha^8$ that are linear in the anomalous magnetic moment. Second, it revealed the contact interaction that is missing in the published correction of order $m\alpha^7$ (Sec.~\ref{sec:contact}). Third, a new version
derived the exchange of photons at order $m\alpha^8$ (Sec.~\ref{sec:ex}). It generates the FW Hamiltonian with all terms needed at this order, the vertices with one and with two photons, and the effective operators of all classes of diagrams.

The contact interactions that result from the exchange of three photons and from radiative loops with momenta of order $m$ are outside the present scope of the generator. They were calculated with separate programs, and so were all
matrix elements. Where independent results exist, the output of the generator agrees with them. This holds for the leading interaction with the anomalous magnetic moment, for the operators due to the exchange of a single photon, for all coefficients of
order $m\alpha^7$, for the recoil correction of this order in hydrogen, and for the logarithm of $\alpha$ at order $m\alpha^8$.

%======================================================================
\section{\texorpdfstring{Corrections through order $m\alpha^7$}{Corrections through order m alpha7}}\label{sec:low}
%======================================================================

\subsection{Leading order}\label{sec:a4}

The leading spin-dependent interaction is the Breit interaction. With the anomalous magnetic moment $a_e$ of the electron it is
\begin{equation}
\begin{aligned}
H_{\rm fs}={}&\frac{\alpha(1+a_e)^2}{4m^2}\Big(\frac{\sv_1\cdot\sv_2}{r^3}-3\,\frac{\sv_1\cdot\rv\,\sv_2\cdot\rv}{r^5}\Big)\\
&+\frac{Z\alpha(1+2a_e)}{4m^2}\sum_a\frac{\rv_a\times\pv_a}{r_a^3}\cdot\sv_a\\
&-\frac{\alpha(3+4a_e)}{4m^2}\,\frac{\rv\times(\pv_1-\pv_2)}{r^3}\cdot\vec S\\
&+\frac{Z\alpha(1+a_e)}{2mM}\sum_a\frac{\rv_a\times\vec P}{r_a^3}\cdot\sv_a ,
\end{aligned}
\label{eq:Hfs}
\end{equation}
where $\vec P=\pv_1+\pv_2$ and $\vec S$ is the total spin. The four lines are the interaction between the magnetic moments of the electrons, the spin--orbit
interaction with the nucleus, the spin--orbit interaction between the electrons, and the interaction of the magnetic moments with the current of the moving
nucleus. The expectation value of $H_{\rm fs}$ with the wave function $\phi$ contains the orders $m\alpha^4$ and $m\alpha^5$ and also those parts of the higher orders
that are proportional to powers of $a_e$, in each case with the nuclear recoil to all orders in $m/M$. We calculated its four matrix elements
with our own wave functions. They agree within $1\times10^{-8}$~a.u.\ with those of Ref.~\cite{PY2009}, which are given there with at least 13 digits and are used in the following. With the constants of the CODATA 2022
adjustment~\cite{CODATA2022} the result is
\begin{equation}
\begin{aligned}
\nuo&=29\,618\,418.757(9)~{\rm kHz},\\
\nut&=2\,297\,717.834(1)~{\rm kHz},
\end{aligned}
\label{eq:lead}
\end{equation}
where the uncertainty is due to that of $\alpha$.

\subsection{\texorpdfstring{Order $m\alpha^6$}{Order m alpha6}}\label{sec:a6}

The correction of order $m\alpha^6$ consists of a first-order and a second-order term,
\begin{equation}
E^{(6)}=\avg{H_{\rm DK}}+\Big\langle H^{(4)}\,\frac1{(E_0-H_0)'}\,H^{(4)}\Big\rangle .
\label{eq:E6}
\end{equation}
$H_{\rm DK}$ is the effective Hamiltonian of Douglas and Kroll~\cite{DK1974}. It contains the relativistic corrections to the exchange of a photon, the simultaneous interaction of an electron
with two photons (seagull terms), and the retardation. Its 15 operators are listed in the left part of Table~\ref{tab:dk}. Individual operators contribute up to 7~MHz and cancel to a large extent. $H^{(4)}$ is the complete Breit Hamiltonian, the sum of $H_{\rm fs}$ for $a_e=0$ and of three spin-independent terms: the relativistic
correction to the kinetic energy, $-p_a^4/8m^3$, the contact interaction with the nucleus, and the orbit--orbit interaction. The prime denotes that the state $2\,^3P$ is excluded from the sum over intermediate states, which can have the
symmetries $^3P$, $^1P$, $^3D$, $^1D$ and $^3F$. The $^1P$ states are especially important. The level $2\,^1P$ lies only 0.0093~a.u.\ above $2\,^3P$, and its admixture lowers the level with $J=1$
by 6.6~MHz.

\begin{table*}[t]
\caption{Effective operators of order $m\alpha^6$~\cite{DK1974} in the form of Ref.~\cite{PY2009} (left part) and the operators linear in the anomalous magnetic moment, which are of order $m\alpha^7$~\cite{PY2009} (right part). The
coefficients are given in atomic units and in units of $m\alpha^7/\pi$, respectively. $p_1^2$ acts to the left. The contributions to the intervals (kHz) were calculated for an infinitely heavy nucleus. Their numerical uncertainties are smaller than 0.01~kHz (left part) and 0.001~kHz (right part). The contact interaction is absent from Ref.~\cite{PY2009}.}
\label{tab:dk}
\begin{ruledtabular}
\begin{tabular}{lrrrrrr}
 & \multicolumn{3}{c}{Order $m\alpha^6$} & \multicolumn{3}{c}{Linear in $a_e$}\\
Operator & Coeff. & $\nuo$ & $\nut$ & Coeff. & $\nuo$ & $\nut$\\
\colrule
$p_1^2\,r_1^{-3}\,(\rv_1\times\pv_1)\cdot\sv_1$ & $-\frac{3Z}8$ & $2091.66$ & $4183.33$ & $-\frac Z4$ & $3.239$ & $6.478$\\
$r^{-3}r_1^{-3}\,(\rv\times\rv_1)\cdot\sv_1\;\rv\cdot\pv_2$ & $Z$ & $153.16$ & $306.32$ & $\frac{3Z}4$ & $0.267$ & $0.534$\\
$r^{-3}r_1^{-3}\;\rv\cdot\sv_1\;\rv_1\cdot\sv_2$ & $\frac Z2$ & $95.19$ & $-38.07$ & $\frac{3Z}4$ & $0.332$ & $-0.133$\\
$r^{-1}r_1^{-3}\,(\rv_1\times\pv_2)\cdot\sv_1$ & & & & $-\frac Z4$ & $-0.460$ & $-0.920$\\
$r^{-4}\,(\rv\times\pv_2)\cdot\sv_1$ & $\frac12$ & $322.39$ & $644.77$ & $\frac12$ & $0.749$ & $1.498$\\
$r^{-6}\;\rv\cdot\sv_1\;\rv\cdot\sv_2$ & $-\frac12$ & $757.12$ & $-302.85$ & $-\frac34$ & $2.638$ & $-1.055$\\
$p_1^2\,r^{-3}\,(\rv\times\pv_1)\cdot\sv_1$ & $\frac58$ & $-868.38$ & $-1736.76$ & $\frac14$ & $-0.807$ & $-1.614$\\
$p_1^2\,r^{-3}\,(\rv\times\pv_2)\cdot\sv_1$ & $-\frac34$ & $-1597.39$ & $-3194.78$ & $-\frac14$ & $-1.237$ & $-2.474$\\
$p_1^2\,r^{-1}\,(\pv_1\times\pv_2)\cdot\sv_1$ & $-\frac i4$ & $2.06$ & $4.12$ & & & \\
$p_1^2\,r^{-3}\;\rv\cdot\pv_2\;(\rv\times\pv_1)\cdot\sv_1$ & $-\frac{3i}4$ & $60.23$ & $120.46$ & $-\frac i2$ & $0.093$ & $0.187$\\
$r^{-5}\,[\,\rv\times(\rv\cdot\pv_2)\,\pv_1]\cdot\sv_1$ & $\frac{3i}8$ & $-80.90$ & $-161.79$ & $\frac{3i}4$ & $-0.376$ & $-0.752$\\
$\pv_1\cdot\sv_1\;r^{-3}\,(\rv\times\pv_2)\cdot\pv_1$ & & & & $-\frac14$ & $-0.483$ & $-0.967$\\
$r^{-5}\,\big[\,\rv\times\big((\rv\times\pv_1)\cdot\sv_1\big)\,\pv_2\big]\cdot\sv_2$ & $-\frac3{16}$ & $-41.58$ & $16.63$ & $-\frac38$ & $-0.193$ & $0.077$\\
$r^{-3}\;\pv_1\cdot\sv_2\;\pv_2\cdot\sv_1$ & $-\frac1{16}$ & $-96.33$ & $38.53$ & $-\frac18$ & $-0.448$ & $0.179$\\
$p_1^2\,r^{-5}\;\rv\cdot\sv_1\;\rv\cdot\sv_2$ & $\frac32$ & $-7334.97$ & $2933.99$ & $\frac{21}{16}$ & $-14.908$ & $5.963$\\
$p_1^2\,r^{-3}\;\rv\cdot\sv_1\;\pv_1\cdot\sv_2$ & $-\frac i4$ & $1266.05$ & $-506.42$ & $-\frac{3i}8$ & $4.411$ & $-1.764$\\
$p_1^2\,r^{-3}\,[\,\rv\cdot\sv_1\,\pv_2\cdot\sv_2+\rv\cdot\sv_2\,\pv_2\cdot\sv_1-3\,r^{-2}\,\rv\cdot\sv_1\,\rv\cdot\sv_2\,\rv\cdot\pv_2]$ & $\frac i8$ & $1988.04$ & $-795.22$ & $\frac i8$ & $4.618$ & $-1.847$\\
$\pv_1\cdot\sv_1\;p_1^i\,r^{-5}\,(3r^ir^j-\delta^{ij}r^2)\,\sigma_2^j$ & & & & $\frac18$ & $-1.643$ & $0.657$\\
\colrule
Sum & & $-3283.647(1)$ & $1512.261(3)$ & & $-4.208$ & $4.047$\\
Contact interaction, Eq.~(\ref{eq:missing}) & & & & & $-1.360$ & $-0.358$\\
\end{tabular}
\end{ruledtabular}
\end{table*}

Table~\ref{tab:a6} contains our results for an infinitely heavy nucleus. The first-order term, the contributions of the $^1P$, $^3D$, $^1D$ and $^3F$ states, and the sum for $\nut$ agree with the published values within
0.01~kHz. For $\nuo$ the contribution of the $^3P$ states is lower than the published one by 0.09~kHz. A possible reason is the slow convergence of the sum over the intermediate states in the earlier calculation. The tensor interaction between the electrons generates in the perturbed wave function a component with relative angular
momentum 3, which for $r\to0$ does not vanish but depends on the direction of $\rv$. Without functions of this type we obtain values between $-4894.27$ and $-4894.33$~kHz, depending on the size of the basis, in agreement with the published one. If they are included (Appendix~\ref{app:num}), the sum converges rapidly
and changes by less than 0.001~kHz when the number of functions is increased from 1184 to 1490. In the final result we use our values.

\begin{table}[t]
\caption{Correction of order $m\alpha^6$ for an infinitely heavy nucleus in kHz compared with the results of Pachucki and Yerokhin (PY)~\cite{PY2009,PY2011}. The rows named by the symmetry of the intermediate states are the
parts of the second-order term. The indented rows show the contributions to the sum over the $^3P$ states, in which $H_{\rm fs}$ is combined with the four parts of $H^{(4)}$. The results of PY are quoted with the published uncertainties. In this and the following tables the sums were calculated before rounding, and their uncertainties are obtained by adding those of the rows in quadrature.}
\label{tab:a6}
\begin{ruledtabular}
\begin{tabular}{lrr}
 & This work & PY\\
\colrule
\multicolumn{3}{l}{\textit{Interval} $\nuo$}\\
First order & $-3283.647(1)$ & $-3283.65\phantom{(2)}$\\
$^3P$ & $-4894.381(2)$ & $-4894.29(2)$\\
\quad $H_{\rm fs}$ & $-4142.708(1)$ & \\
\quad $-p_a^4/8m^3$ & $751.696(1)$ & \\
\quad $\delta^3(r_a)$ & $811.664(1)$ & \\
\quad orbit--orbit & $-2315.032(1)$ & \\
$^1P$ & $6595.639(1)$ & $6595.64\phantom{(2)}$\\
$^3D$ & $26.335(1)$ & $26.33\phantom{(2)}$\\
Sum & $-1556.053(3)$ & $-1555.97(2)$\\
\colrule
\multicolumn{3}{l}{\textit{Interval} $\nut$}\\
First order & $1512.261(3)$ & $1512.25\phantom{(2)}$\\
$^3P$ & $-1569.621(2)$ & $-1569.62\phantom{(2)}$\\
\quad $H_{\rm fs}$ & $149.501(1)$ & \\
\quad $-p_a^4/8m^3$ & $-683.314(1)$ & \\
\quad $\delta^3(r_a)$ & $-836.361(1)$ & \\
\quad orbit--orbit & $-199.449(1)$ & \\
$^1P$ & $-6595.639(1)$ & $-6595.64\phantom{(2)}$\\
$^3D$ & $50.500(1)$ & $50.50\phantom{(2)}$\\
$^1D$ & $22.195(1)$ & $22.20\phantom{(2)}$\\
$^3F$ & $52.237(1)$ & $52.24\phantom{(2)}$\\
Sum & $-6528.068(4)$ & $-6528.07\phantom{(2)}$\\
\end{tabular}
\end{ruledtabular}
\end{table}

The finite mass of the nucleus changes this correction in three ways. The matrix elements scale with powers of the reduced mass. The mass
polarization, that is, the term $\pv_1\cdot\pv_2/M$ contained in Eq.~(\ref{eq:H0}), modifies the wave function, the energies and the sum over intermediate states. In
addition there are operators proportional to $m/M$, which were derived in Ref.~\cite{PY2009}. As Table~\ref{tab:rec6} shows, all contributions agree with
Refs.~\cite{PY2009,PY2011} within 0.01~kHz, except for the effect of the mass polarization on the second-order term with $^3P$ intermediate states. We obtain
\begin{equation}
\delta\nuo=-3.540(3)~{\rm kHz},\qquad\delta\nut=-2.193(3)~{\rm kHz},
\label{eq:pol}
\end{equation}
whereas the published values are $-3.66$ and $-1.87$~kHz. The earlier values of Drake~\cite{Drake2002}, $-3.66(4)$ and $-2.15(11)$~kHz, agree with Refs.~\cite{PY2009,PY2011} for $\nuo$ and with our result for $\nut$.

\begin{table}[t]
\caption{Recoil correction of order $m\alpha^6(m/M)$ in kHz compared with PY~\cite{PY2009,PY2011} and with Drake~\cite{Drake2002}, whose values are quoted from Refs.~\cite{PY2009,PY2011b}. The contributions are divided into the effects of
the reduced mass, of the mass polarization, and of the additional operators proportional to $m/M$. The second-order terms were calculated with $a_e$ included in $H_{\rm fs}$. Where no uncertainty is given for our results, it is smaller than 0.001~kHz.}
\label{tab:rec6}
\begin{ruledtabular}
\begin{tabular}{lrrr}
 & This work & PY & Drake\\
\colrule
\multicolumn{4}{l}{\textit{Interval} $\nuo$}\\
First order, mass & $2.433\phantom{(00)}$ & & \\
First order, polarization & $-0.655\phantom{(00)}$ & & \\
First order, operators & $-1.348\phantom{(00)}$ & & \\
First order, sum & $0.430\phantom{(00)}$ & $0.43$ & $0.44\phantom{(00)}$\\
$^3P$, mass & $3.261\phantom{(00)}$ & $3.26$ & $3.25\phantom{(00)}$\\
$^3P$, polarization & $-3.540(3)\phantom{0}$ & $-3.66$ & $-3.66(4)\phantom{0}$\\
$^3P$, operators & $-0.695\phantom{(00)}$ & $-0.69$ & $-0.06\phantom{(00)}$\\
$^1P$, mass & $-4.537\phantom{(00)}$ & $-4.54$ & $-4.52\phantom{(00)}$\\
$^1P$, polarization & $-7.680\phantom{(00)}$ & $-7.68$ & $-7.66\phantom{(00)}$\\
$^1P$, operators & $2.926\phantom{(00)}$ & $2.93$ & $1.87\phantom{(00)}$\\
$^3D$ & $-0.011\phantom{(00)}$ & $-0.01$ & \\
Sum & $-9.846(3)\phantom{0}$ & $-9.96$ & $-10.37(5)\phantom{0}$\\
\colrule
\multicolumn{4}{l}{\textit{Interval} $\nut$}\\
First order, mass & $-0.953\phantom{(00)}$ & & \\
First order, polarization & $2.432\phantom{(00)}$ & & \\
First order, operators & $-1.846\phantom{(00)}$ & & \\
First order, sum & $-0.368\phantom{(00)}$ & $-0.36$ & $-0.39\phantom{(00)}$\\
$^3P$, mass & $1.172\phantom{(00)}$ & $1.17$ & $1.17\phantom{(00)}$\\
$^3P$, polarization & $-2.193(3)\phantom{0}$ & $-1.87$ & $-2.15(11)$\\
$^3P$, operators & $0.910\phantom{(00)}$ & $0.91$ & $0.91\phantom{(00)}$\\
$^1P$, sum & $9.291\phantom{(00)}$ & $9.29$ & $10.31\phantom{(00)}$\\
$^3D$, $^1D$, $^3F$ & $0.010\phantom{(00)}$ & $0.01$ & \\
Sum & $8.822(3)\phantom{0}$ & $9.15$ & $9.80(11)$\\
\end{tabular}
\end{ruledtabular}
\end{table}

\looseness=-1 The difference from Refs.~\cite{PY2009,PY2011} is larger than the uncertainty of the measurements, and we have therefore tested our value in several ways (Appendix~\ref{app:num}). A second program, which uses a
different type of basis functions and none of the operator identities of the first one, agrees with it in every partial contribution. The regularized operators that were derived
later for the energy of the centroid~\cite{PYP2016} lead to the same result. A third calculation, with Hylleraas functions and with the operators of Eq.~(\ref{eq:reg4}), agrees with Eq.~(\ref{eq:pol}) within 0.002~kHz. For two electrons in a harmonic trap, a problem that can be solved exactly, the second-order terms
with mass polarization are reproduced within 2.5\%, the accuracy of the extrapolation in the angular momentum. The total recoil correction to $\nus$ finally has the correct limit for $Z\to\infty$, which follows from the Dirac equation. The origin of the
difference from the previous value has not yet been identified. The measurement of $\nut$ favors our result, as discussed in Sec.~\ref{sec:results}.

\subsection{\texorpdfstring{Order $m\alpha^7$}{Order m alpha7}}\label{sec:a7}

The correction of order $m\alpha^7$ was derived in Refs.~\cite{P2006,PY2009,PY2010}. It has four sources. The first one is the exchange of two photons between the electrons and the modification
of the one-photon exchange by the form factors of the electron and by the vacuum polarization. In atomic units and in units of $m\alpha^7$ it leads to the interaction
\begin{equation}
\begin{aligned}
\delta H={}&i\sv_1\!\cdot\Big(\pv_1\times\Big[\Big(\frac{69}{10}+3\ln\alpha\Big)\delta^3(r)-\frac3{4\pi r^3}\Big]\pv_1\Big)\\
&+(\sv_1\!\cdot\!\nabla)(\sv_2\!\cdot\!\nabla)\\
&\quad\times\Big[\Big({-}\frac{33}{20}+\frac12\ln\alpha\Big)\delta^3(r)-\frac1{8\pi r^3}\Big]\\
&+Z\Big[\frac{91}{360}+\frac13\ln(Z\alpha)^{-2}\Big]\\
&\quad\times\sum_ai\sv_a\!\cdot\big(\pv_a\times\delta^3(r_a)\,\pv_a\big).
\end{aligned}
\label{eq:HQ}
\end{equation}
Here and below $1/r^3$ in combination with a delta function denotes the regularized function, that is, the limit of $\theta(r-a)/r^3+4\pi(\gamma+\ln a)\,\delta^3(r)$ for $a\to0$, where $\gamma$ is Euler's constant.

We derived this interaction anew with the operator generator. The contributions of the three ranges of the photon momentum contain poles in $\epsilon$, which cancel in the sum. The result agrees with Ref.~\cite{PY2009} in every coefficient.

Second, the spin-independent interactions of order $m\alpha^5$, which are responsible for the Lamb shift, act in second order together with $H_{\rm fs}$. Third, the anomalous
magnetic moment appears in both terms of Eq.~(\ref{eq:E6}). Its first-order contribution is given in the right part of Table~\ref{tab:dk}. Finally, photons with $k\sim m\alpha^2$ are emitted and absorbed by the atom as a whole. We evaluated all
contributions with our own wave functions. As Table~\ref{tab:a7} shows, the results agree with the published ones within 0.02~kHz, apart from the additional contact term of Sec.~\ref{sec:contact}. For the photons with $k\sim m\alpha^2$ we obtain $-20.77(4)$ and $5.86(4)$~kHz and use the more accurate published values, $-20.810(1)$ and $5.856(1)$~kHz~\cite{PY2010,PY2011}.

\begin{table}[t]
\caption{Correction of order $m\alpha^7$ in kHz compared with the results of Pachucki and Yerokhin (PY)~\cite{PY2009,PY2010}. All rows except the first four contain only terms without
$\ln\alpha$ and $\ln(Z\alpha)$. The contribution of the photons with $k\sim m\alpha^2$ is the published one, which is more accurate than ours. Where no uncertainty is given for our results, it is smaller than 0.001~kHz.}
\label{tab:a7}
\begin{ruledtabular}
\begin{tabular}{lrr}
 & This work & PY\\
\colrule
\multicolumn{3}{l}{\textit{Interval} $\nuo$}\\
Logarithmic terms & $82.592\phantom{(0)}$ & $82.59$\\
\quad nucleus, first order & $31.822\phantom{(0)}$ & \\
\quad nucleus, second order & $42.505\phantom{(0)}$ & \\
\quad electrons & $8.266\phantom{(0)}$ & \\
Two photons, Eq.~(\ref{eq:HQ}) & $21.730\phantom{(0)}$ & $21.73$\\
Second order, $m\alpha^5$ terms & $11.422\phantom{(0)}$ & $11.42$\\
Second order, $a_e$ & $8.962\phantom{(0)}$ & $8.96$\\
First order, $a_e$ & $-4.208\phantom{(0)}$ & $-4.21$\\
Contact term, Eq.~(\ref{eq:missing}) & $-1.360\phantom{(0)}$ & \\
Photons with $k\sim m\alpha^2$ & $-20.810(1)$ & $-20.81$\\
\quad atom perturbed by $H_{\rm fs}$ & & $-25.42$\\
\quad spin-dependent current & & $4.61$\\
Total & $98.329(1)$ & $99.68$\\
\colrule
\multicolumn{3}{l}{\textit{Interval} $\nut$}\\
Logarithmic terms & $-10.088\phantom{(0)}$ & $-10.09$\\
\quad nucleus, first order & $63.643\phantom{(0)}$ & \\
\quad nucleus, second order & $-43.798\phantom{(0)}$ & \\
\quad electrons & $-29.934\phantom{(0)}$ & \\
Two photons, Eq.~(\ref{eq:HQ}) & $7.416\phantom{(0)}$ & $7.42$\\
Second order, $m\alpha^5$ terms & $-1.214\phantom{(0)}$ & $-1.21$\\
Second order, $a_e$ & $-26.042\phantom{(0)}$ & $-26.02$\\
First order, $a_e$ & $4.047\phantom{(0)}$ & $4.05$\\
Contact term, Eq.~(\ref{eq:missing}) & $-0.358\phantom{(0)}$ & \\
Photons with $k\sim m\alpha^2$ & $5.856(1)$ & $5.86$\\
\quad atom perturbed by $H_{\rm fs}$ & & $-3.36$\\
\quad spin-dependent current & & $9.22$\\
Total & $-20.383(1)$ & $-20.00$\\
\end{tabular}
\end{ruledtabular}
\end{table}

\subsection{\texorpdfstring{Additional contact term of order $m\alpha^7$}{Additional contact term of order m alpha7}}\label{sec:contact}

The first-order contribution of the anomalous magnetic moment is obtained from the FW Hamiltonian of a particle with an arbitrary magnetic
moment, expanded to the order $1/m^3$. When the generator was applied to this Hamiltonian, it produced a contact interaction in addition to the operators of Table~\ref{tab:dk}. The interaction is due to the terms
\begin{equation}
\delta H_{\rm FW}=\frac{e\,a_e}{16m^3}\Big[\big\{\pv,\nabla\times\vec B-\partial_t\vec E\big\}-\sv\cdot\nabla^2\vec B\Big],
\label{eq:FWmiss}
\end{equation}
which are absent from Eq.~(64) of Ref.~\cite{PY2009}. According to the Maxwell equations $\nabla\times\vec B-\partial_t\vec E$ is the current density of the other particles. The
terms are thus different from zero only if two electrons are at the same point. A simple delta function would not contribute in a triplet state. Here, however,
each term contains two derivatives and does not vanish for the $2\,^3P$ state.

The effective interaction can also be obtained by hand. At the position of the first electron, the second one produces the current density
\begin{equation}
\frac{e}{2m}\Big[\big\{\pv_2,\delta^3(r)\big\}+\nabla\times\sv_2\,\delta^3(r)\Big],
\label{eq:J2}
\end{equation}
which consists of the convection current and the curl of the magnetization. In the static limit $\nabla^2\vec B$ is equal to minus the curl of this current. If we insert both quantities into
Eq.~(\ref{eq:FWmiss}) and add the contribution with the electrons interchanged, the spin-dependent part is
\begin{equation}
\begin{aligned}
\delta H=\frac{\alpha^2}{2m^4}\Big[&-i\sv_1\!\cdot\big(\pv_1\times\delta^3(r)\,\pv_1\big)\\
&+\frac14\,(\sv_1\!\cdot\!\nabla)(\sv_2\!\cdot\!\nabla)\,\delta^3(r)\Big],
\end{aligned}
\label{eq:missing}
\end{equation}
where $e^2=4\pi\alpha$ and $a_e=\alpha/2\pi$ have been used. The generator gives the same coefficients. The interaction contributes $-1.360$~kHz to $\nuo$ and $-0.358$~kHz to $\nut$.

Since the agreement with the measurements depends on this contribution, we have verified it in three independent ways. First, both parts of Eq.~(\ref{eq:FWmiss}) are contained in the general
nonrelativistic Lagrangian of order $1/m^3$~\cite{Manohar1997} and in the FW Hamiltonian of Ref.~\cite{PYP2024}, with coefficients that agree with ours for a pointlike particle with a constant anomalous moment. Second, we calculated the amplitude for the exchange of one photon
between two free electrons with anomalous moments. The FW Hamiltonian reproduces it only if Eq.~(\ref{eq:FWmiss}) is included. Third, the hyperfine splitting of the $2P_{3/2}$ state of an electron bound to a heavy nucleus can be calculated directly from the Dirac equation with an
anomalous moment. The effective operators reproduce its part linear in $a_e$ (Table~\ref{tab:tests}), again only with Eq.~(\ref{eq:FWmiss}).

\subsection{\texorpdfstring{Recoil correction of order $m\alpha^7$}{Recoil correction of order m alpha7}}\label{sec:recoil7}

The recoil correction of order $m\alpha^7(m/M)$ has, to our knowledge, not been calculated before. It has three parts. The first one is the change of the terms of Table~\ref{tab:a7} due to the reduced
mass and the mass polarization. The second one consists of the radiative corrections to the interaction of the electrons with the current of the nucleus, which is the last line of
Eq.~(\ref{eq:Hfs}). The third part is the exchange of photons between the electrons and the nucleus beyond the instantaneous interaction. Because the total momentum of the atom is zero, the nucleus has a current that is
proportional to the current of the electrons, and it takes part in the emission and absorption of the photons with $k\sim m\alpha^2$. For photons with larger momenta one obtains contact interactions similar to those
in Eq.~(\ref{eq:HQ}).

The formulas are given in Appendix~\ref{app:num}. For the $2P$ levels of hydrogen they agree with a calculation that does not use an expansion in
$Z\alpha$~\cite{YS2016}. In helium the individual contributions are as large as 0.07~kHz, but they largely cancel, and the sum is
\begin{equation}
\delta\nuo=0.036(10)~{\rm kHz},\qquad\delta\nut=0.032(10)~{\rm kHz}.
\label{eq:rec7}
\end{equation}

%======================================================================
\section{\texorpdfstring{Order $m\alpha^8$: exchange of photons between the electrons}{Order m alpha8: exchange of photons between the electrons}}\label{sec:ex}
%======================================================================

We now turn to the correction of order $m\alpha^8$ and begin with the exchange of photons between the electrons. Contributions in which a photon is emitted and
absorbed by the same electron follow in Sec.~\ref{sec:rad}. The recoil at this order is expected to be of the order of 0.01~kHz and is neglected. To simplify the formulas, we set
$m=1$ and omit the powers of $\alpha$.

\subsection{Two momentum scales}\label{sec:scales}

\begin{figure*}[t]
\centering
\includegraphics[width=0.985\textwidth]{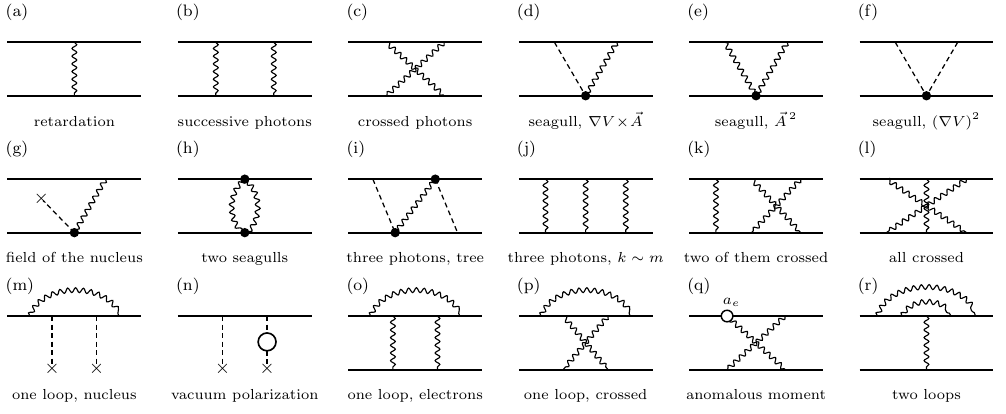}
\caption{Diagrams that contribute at order $m\alpha^8$. Straight lines are electrons, wavy lines are transverse photons, and dashed lines represent the Coulomb interaction. Crosses denote the nucleus, and dots
denote the seagull vertices, in which an electron interacts with two photons. (a)--(i): exchange of photons with $k\sim m\alpha$. (j)--(l): exchange of three photons with $k\sim m$.
(m)--(r): examples of radiative corrections, where $a_e$ is the anomalous magnetic moment. In (j)--(l) and (o)--(r) the wavy lines stand for all components of the photon.}
\label{fig:diag}
\end{figure*}

The momentum $k$ of the exchanged photons is of the order $m\alpha$ or $m$. Accordingly, the operator of this order is the sum
\begin{equation}
\medmuskip=1.2mu\thickmuskip=3mu
H^{(8)}=\underbrace{H_{00}+H_{10}+H_{20}+H_{21}+H_{22}+H_{32}}_{\textstyle k\sim m\alpha}\,+\underbrace{H_{\rm H}}_{\textstyle k\sim m}.
\label{eq:H8}
\end{equation}
The first index of $H_{ns}$ is the number $n$ of the exchanged photons, and the second one is the number $s$ of the seagull vertices, in which an electron interacts with two photons at the same point. Only the terms of order $m\alpha^8$ are taken. The operator $H_{\rm H}$ is the hard correction. Photons with $k\sim m\alpha^2$ contribute at this order only in combination with the anomalous magnetic moment (Sec.~\ref{sec:rad}). Figure~\ref{fig:diag} shows the diagrams: (a) belongs to $H_{10}$, (b) and (c) to $H_{20}$, (d) to (g) to $H_{21}$, (h) to $H_{22}$, (i) to $H_{32}$, and (j) to (l) to $H_{\rm H}$. In (g) one of the two photons belongs to the field of the nucleus. If the other one is not retarded, this diagram is included in $H_{10}$.

The two parts are calculated separately in $d=3-2\epsilon$ dimensions, each after an expansion in the parameter that is small at its scale. Power divergences vanish in dimensional regularization, and a pole in $\epsilon$ remains in each part. For the fine structure only the two contact interactions~(\ref{eq:cee}) can be multiplied by a pole, and in the sum of the two parts the poles cancel. The expectation values of the contact interactions with the wave function in $d$ dimensions contain also terms of order $\epsilon$. Since they are multiplied by opposite poles, they cancel as well, and only the values in three dimensions are needed. This holds if the algebra of the spins and of the photon polarizations is also done in $d$ dimensions, because then the same operators appear in both parts. What remains is a logarithm of $\alpha$, which is due to the momenta between $m\alpha$ and $m$.

In the following we give for each class the pole, including that of the corresponding terms of second and third order in Eq.~(\ref{eq:Eexp}). The finite parts of the individual classes depend on the representation of the Hamiltonian, and only their sum is given in Sec.~\ref{sec:nrres}.

\subsection{\texorpdfstring{Operators for $k\sim m\alpha$}{Operators for k of the order m alpha}}\label{sec:heff}

\emph{No photon.} Each electron interacts only with the static field of the nucleus. Apart from terms without spin, the FW Hamiltonian gives for $r_a>0$
\begin{equation}
\begin{aligned}
H_{00}=\sum_a\Big[&\frac{31}{512}\,\Big\{p_a^4,\,\frac Z{r_a^3}\,\sv_a\!\cdot(\rv_a\times\pv_a)\Big\}\\
&+\frac9{256}\,p_a^2\,\frac Z{r_a^3}\,\sv_a\!\cdot(\rv_a\times\pv_a)\,p_a^2\\
&-\frac5{16}\,\frac{Z^2}{r_a^6}\,\sv_a\!\cdot(\rv_a\times\pv_a)\Big].
\end{aligned}
\label{eq:H00}
\end{equation}

\emph{One photon.} Let $\rho_a$ and $\vec j_a$ be the charge and the current of electron $a$ in the FW Hamiltonian. The exchange of a Coulomb photon and of a transverse photon gives
\begin{equation}
\begin{aligned}
H_{10}={}&\int\!\frac{d^3k}{(2\pi)^3}\,\frac{4\pi}{k^2}\,\bigg\{\rho_1(\vec k)\,\rho_2(-\vec k)\\
&-\frac12\Big[\vec j_1(\vec k)\cdot\frac k{k+H_0-E_0}\,\vec j_2(-\vec k)\\
&\qquad+(1\leftrightarrow2)\Big]\bigg\}.
\end{aligned}
\label{eq:H10}
\end{equation}
Only the components of the currents perpendicular to $\vec k$ contribute. The energy denominator is expanded in $(H_0-E_0)/k$,
\begin{equation}
\frac k{k+H_0-E_0}\to1+\frac{(H_0-E_0)^2}{k^2}+\frac{(H_0-E_0)^4}{k^4}.
\label{eq:exp}
\end{equation}
The first term is the instantaneous exchange, and the other two are the retardation. The odd powers belong to the odd orders in $\alpha$. With the nonrelativistic charge and current
\begin{equation}
\rho_a=e^{i\vec k\cdot\rv_a},\quad\vec j_a=\Big(\pv_a+\frac i2\,\sv_a\times\vec k\Big)\,e^{i\vec k\cdot\rv_a}
\label{eq:jnr}
\end{equation}
the first term is the Coulomb and the Breit interaction. A relativistic correction to $\rho_a$, to $\vec j_a$ or to $H_0$ costs a factor $\alpha^2$, and so does each factor $(H_0-E_0)^2/k^2$. At order $m\alpha^8$ one therefore needs the first term of Eq.~(\ref{eq:exp}) with two such corrections, the second one with one correction, and the third one in the lowest order. The pole of $H_{00}$ and of the instantaneous exchange is
\begin{equation}
\begin{aligned}
\delta H={}&-\frac{\pi}{24\,\epsilon}\,i\sv_1\!\cdot\big(\pv_1\times\delta^3(r)\,\pv_1\big)\\
&-\frac{203\pi}{480\,\epsilon}\,(\sv_1\!\cdot\!\nabla)(\sv_2\!\cdot\!\nabla)\,\delta^3(r).
\end{aligned}
\label{eq:p10}
\end{equation}

\emph{Two photons, no seagull vertex.} Both photons are transverse and couple to the currents~(\ref{eq:jnr}). The operator follows from the time-ordered diagrams with four currents, whose energy denominators are expanded to the first order in $(H_0-E_0)/k$. The iteration of $H_{10}$, which is contained in the second-order term of Eq.~(\ref{eq:Eexp}), is subtracted. The result is given in Eq.~(\ref{eq:red}). The pole of $H_{20}$ and of the retardation in $H_{10}$ is
\begin{equation}
\begin{aligned}
\delta H={}&-\frac{5\pi}{8\,\epsilon}\,i\sv_1\!\cdot\big(\pv_1\times\delta^3(r)\,\pv_1\big)\\
&+\frac{27\pi}{160\,\epsilon}\,(\sv_1\!\cdot\!\nabla)(\sv_2\!\cdot\!\nabla)\,\delta^3(r).
\end{aligned}
\label{eq:p20}
\end{equation}

\emph{Two photons, one seagull vertex.} The terms of the FW Hamiltonian that are quadratic in the fields of the other electron give, in the lowest order,
\begin{equation}
\begin{aligned}
H_{21}^{(6)}=\sum_a\Big[&\frac18\Big(\nabla_a\frac1r\Big)^2+\frac12\,\vec A_a^{\,2}\\
&-\frac12\,\sv_a\!\cdot\Big(\nabla_a\frac1r\times\vec A_a\Big)\Big],
\end{aligned}
\label{eq:Hpair}
\end{equation}
where $\vec A_a$ is the vector potential that the other electron produces at the position of electron $a$,
\begin{equation}
A_1^i=\frac1{2r}\Big(\delta^{ij}+\frac{r^ir^j}{r^2}\Big)\,p_2^j+\frac{(\sv_2\times\rv)^i}{2r^3}.
\label{eq:Aa}
\end{equation}
The three terms are due to two Coulomb photons, to two transverse photons, and to one photon of each kind. Products of operators that do not commute are symmetrized. The coefficient of the last one contains the effect of the electric field $-\partial_t\vec A$ of the transverse photon, which was eliminated by a unitary transformation~\cite{PYP2016}. At order $m\alpha^8$ Eq.~(\ref{eq:Hpair}) is needed with one relativistic correction or with the retardation of the transverse photons, as in Eq.~(\ref{eq:exp}). The pole is
\begin{equation}
\begin{aligned}
\delta H={}&\frac1\epsilon\Big(\frac{\pi}{12}+\frac{7\pi}{16}-\frac{5\pi}{16}\Big)\,i\sv_1\!\cdot\big(\pv_1\times\delta^3(r)\,\pv_1\big)\\
&+\frac1\epsilon\Big(\!-\frac{3\pi}{320}+\frac{13\pi}{120}+\frac{31\pi}{120}\Big)\,(\sv_1\!\cdot\!\nabla)(\sv_2\!\cdot\!\nabla)\,\delta^3(r),
\end{aligned}
\label{eq:p21}
\end{equation}
where the three terms in each bracket are due to two Coulomb photons, to one photon of each kind, and to two transverse photons.

\emph{Two photons, two seagull vertices.} Both electrons interact with both photons at one point. If at least one of the photons is transverse, the result is, apart from a term without spin,
\begin{equation}
H_{22}=\frac3{32\,r^6}\,\Big(\frac{3\,\sv_1\!\cdot\rv\;\sv_2\!\cdot\rv}{r^2}-\sv_1\!\cdot\sv_2\Big).
\label{eq:H22}
\end{equation}
The pole is
\begin{equation}
\delta H=\frac{3\pi}{320\,\epsilon}\,(\sv_1\!\cdot\!\nabla)(\sv_2\!\cdot\!\nabla)\,\delta^3(r).
\label{eq:p22}
\end{equation}
The corresponding term with two Coulomb photons has the coefficient $\frac1{32}$ in Eq.~(\ref{eq:H22}) and is included in $H_{21}$.

\emph{Three photons.} Both electrons have a seagull vertex. The two vertices are connected by one transverse photon, and each of them absorbs a further photon that is emitted by the other electron. Since this photon can be a transverse or a Coulomb photon, one obtains
\begin{equation}
\begin{aligned}
H_{32}={}&-\Big(\vec A_1-\frac12\,\sv_1\times\nabla_1\frac1r\Big)^{\!i}\,\frac1{2r}\Big(\delta^{ij}+\frac{r^ir^j}{r^2}\Big)\\
&\quad\times\Big(\vec A_2-\frac12\,\sv_2\times\nabla_2\frac1r\Big)^{\!j}.
\end{aligned}
\label{eq:3T}
\end{equation}
The pole is
\begin{equation}
\begin{aligned}
\delta H={}&\frac{\pi}{6\,\epsilon}\,i\sv_1\!\cdot\big(\pv_1\times\delta^3(r)\,\pv_1\big)\\
&-\frac{\pi}{60\,\epsilon}\,(\sv_1\!\cdot\!\nabla)(\sv_2\!\cdot\!\nabla)\,\delta^3(r).
\end{aligned}
\label{eq:p32}
\end{equation}

All operators were derived with the generator described in Sec.~\ref{sec:gen}. Appendix~\ref{app:ops} contains the relativistic corrections to $\rho_a$ and $\vec j_a$ and the list of the spin-dependent operators in coordinate space.

\begin{table}[t]
\caption{Correction of order $m\alpha^8$ in kHz. Only contributions that are finite by themselves are listed. The exchange of photons is the contribution of all operators in Eq.~(\ref{eq:H8}). $G'=1/(E_0-H_0)'$ is the reduced Green function, $H_{\rm fs}^{(1)}$ is the part of $H_{\rm fs}$ that is linear in $a_e$, and $a_e^{(2)}$ is the two-loop part of $a_e$. The second column gives the number of the equation. Where no uncertainty is given, it is smaller than 0.001~kHz.}
\label{tab:a8}
\begin{ruledtabular}
\begin{tabular}{lcrr}
 & Eq. & $\nuo$ & $\nut$\\
\colrule
Exchange of photons & (\ref{eq:nr}) & $2.497(10)$ & $-1.609(8)$\\
\colrule
\multicolumn{4}{l}{\textit{One radiative loop}}\\
$2\avg{H_{\rm fs}\,G'\,\delta H}$, term with $A$ & (\ref{eq:AC}) & $0.530$ & $-0.545$\\
$\avg{\delta H}$, term with $C$ & (\ref{eq:AC}) & $0.252$ & $0.503$\\
$\avg{\delta H_{ee}}$ & (\ref{eq:rad1ee}) & $0.404(5)$ & $0.039(5)$\\
$\avg{\delta H_{ee}'}$ & (\ref{eq:aeex}) & $0.304$ & $-0.013$\\
$2\avg{H_{\rm fs}^{(1)}\,G'\,H_{\rm ex}}$ & (\ref{eq:Hex5}) & $0.015$ & $-0.003$\\
Exchange with $k\sim m\alpha^2$, $\propto a_e$ & & $0.001$ & $-0.001$\\
Sum & & $1.505(5)$ & $-0.020(5)$\\
\colrule
\multicolumn{4}{l}{\textit{Two radiative loops}}\\
$2\avg{H_{\rm fs}^{(1)}\,G'\,H_{\rm Lamb}}$, one loop & (\ref{eq:HL}) & $0.005$ & $-0.312$\\
$2\avg{H_{\rm fs}\,G'\,H_{\rm Lamb}}$, two loops & (\ref{eq:HL}) & $0.005$ & $-0.005$\\
$\avg{\delta H}$, terms with $r_a$ & (\ref{eq:twoloop}) & $0.082$ & $0.165$\\
$\avg{\delta H}$, terms with $r$ & (\ref{eq:twoloop}) & $-0.170$ & $-0.048$\\
Self-energy with $k\sim m\alpha^2$, $\propto a_e$ & & $-0.011$ & $0.091$\\
$E^{(6)}$, terms $\propto a_e^{(2)}$ and $a_e^2$ & (\ref{eq:E6}) & $-0.002$ & $0.013$\\
Sum & & $-0.092$ & $-0.096$\\
\colrule
Total & & $3.910(11)$ & $-1.725(9)$\\
\end{tabular}
\end{ruledtabular}
\end{table}

\subsection{\texorpdfstring{Photons with momenta of order $m$}{Photons with momenta of order m}}\label{sec:hard}

For $k\sim m$ three photons are exchanged at a single point, and $H_{\rm H}$ is a sum of the two contact interactions~(\ref{eq:cee}). Their coefficients follow from the scattering amplitude of two free electrons that exchange three photons, Figs.~\ref{fig:diag}(j) to~\ref{fig:diag}(l). In the photon momenta no expansion is made. The amplitude is expanded in the relative momenta of the electrons before and after the scattering. For the fine structure one needs the term that is linear in both of them, so that the energies of the electrons can be set equal to $m$. Higher powers of these momenta contribute at order $m\alpha^{10}$. The iterations of the interactions of lower order vanish in dimensional regularization.

There are six diagrams, which differ in the order of the three photon vertices on one of the electron lines; Figs.~\ref{fig:diag}(j) to~\ref{fig:diag}(l) show the three types. They are calculated in the Feynman gauge with Dirac matrices in $4-2\epsilon$ dimensions. The projection on the two contact interactions leads to about 6000 two-loop integrals, which are reduced to four by integration by parts~\cite{Laporta2000}. These are the square of the one-loop integral with a single massive propagator and three two-loop integrals of the self-energy type, in which one, two, or three of the three propagators are massive. They were calculated with 110 digits, and the coefficients of their expansions in $\epsilon$ were expressed by $\pi^2$, $\ln2$, and $\zeta(3)$ with the PSLQ algorithm~\cite{Ferguson1999}. The poles of higher order than $1/\epsilon$ cancel, and the result is
\begin{equation}
\begin{aligned}
H_{\rm H}={}&\Big[\frac{7\pi}{24\,\epsilon}+\frac{29\pi}{12}\ln2-\frac{31\pi}{96}+\frac{51\,\zeta(3)}{8\pi}-\frac{10}{3\pi}\Big]\\
&\quad\times i\sv_1\!\cdot\big(\pv_1\times\delta^3(r)\,\pv_1\big)\\
&+\Big[-\frac{23\pi}{240\,\epsilon}+\frac{43109\pi}{43200}-\frac{101\pi}{120}\ln2\\
&\qquad-\frac{107\,\zeta(3)}{80\pi}+\frac{47}{40\pi}\Big]\,(\sv_1\!\cdot\!\nabla)(\sv_2\!\cdot\!\nabla)\,\delta^3(r).
\end{aligned}
\label{eq:hard3}
\end{equation}
As usual, the factor $(4\pi)^\epsilon e^{-\gamma\epsilon}$ of each of the two loops is omitted. The constants in the two brackets are 5.6262 and 1.1644. A second calculation, with time-ordered diagrams in the Coulomb gauge and with a numerical integration, gave the same poles and the constants 5.71(16) and 1.16(2).

\subsection{\texorpdfstring{Matrix elements for $k\sim m\alpha$}{Matrix elements for k of the order m alpha}}\label{sec:pos}

The operators are highly singular at the nucleus and for $r\to0$. As in the lower orders~\cite{PYP2016}, we transform them to a regular form with the help of the Schr\"odinger equation before the matrix elements are calculated. The Breit Hamiltonian, which contains $p_a^4$ and $\delta^3(r_a)$, is written as
\begin{equation}
\begin{aligned}
H^{(4)}={}&\frac14\sum_a\sv_a\!\cdot\pv_a\,(V-E_0)\,\sv_a\!\cdot\pv_a+\frac14\,p_1^2\,p_2^2\\
&+H_B-\frac18\sum_a\big\{p_a^2,\,H_0-E_0\big\},
\end{aligned}
\label{eq:reg4}
\end{equation}
where $V$ is the potential in $H_0$, and $H_B$ is the exchange of a transverse photon in the lowest order. In the first term the momenta act only on the wave functions. The last term vanishes in first order. In the higher orders it cancels an energy denominator, and the resulting operators are combined with $H^{(6)}$ and $H^{(8)}$. After this transformation the first-, second- and third-order terms of $E^{(8)}$ in Eq.~(\ref{eq:Eexp}) are finite at the nucleus.

The terms that are singular for $r\to0$ are separated in $d$ dimensions. They yield the poles, which multiply the contact interactions~(\ref{eq:cee}). The remaining regular operators are evaluated in three dimensions with the wave function of the $2\,^3P$ state (Appendix~\ref{app:num}).

\subsection{Result and tests}\label{sec:nrres}

The sum of all contributions to the exchange of photons is
\begin{equation}
\delta\nuo=2.497(10)~{\rm kHz},\qquad\delta\nut=-1.609(8)~{\rm kHz}.
\label{eq:nr}
\end{equation}
The uncertainty is that of the matrix elements for $k\sim m\alpha$, mainly of the second-order terms. Table~\ref{tab:a8} lists the result together with the radiative corrections of Sec.~\ref{sec:rad}.

The poles of the operators with $k\sim m\alpha$, Eqs.~(\ref{eq:p10}) to~(\ref{eq:p32}), add up to
\begin{equation}
\begin{aligned}
\delta H={}&-\frac{7\pi}{24\,\epsilon}\,i\sv_1\!\cdot\big(\pv_1\times\delta^3(r)\,\pv_1\big)\\
&+\frac{23\pi}{240\,\epsilon}\,(\sv_1\!\cdot\!\nabla)(\sv_2\!\cdot\!\nabla)\,\delta^3(r),
\end{aligned}
\label{eq:psum}
\end{equation}
and this cancels exactly the pole of $H_{\rm H}$ in Eq.~(\ref{eq:hard3}). What remains is the logarithmic term
\begin{equation}
\begin{aligned}
E_{\rm log}={}&-\frac{7\pi}6\ln\alpha^{-1}\,\avg{i\sv_1\!\cdot(\pv_1\times\delta^3(r)\,\pv_1)}\\
&+\frac{23\pi}{60}\ln\alpha^{-1}\,\avg{(\sv_1\!\cdot\!\nabla)(\sv_2\!\cdot\!\nabla)\,\delta^3(r)},
\end{aligned}
\label{eq:elog}
\end{equation}
which is included in Eq.~(\ref{eq:nr}). The cancellation of the poles is the most stringent test of the calculation, because the two sides were obtained with different methods and in different gauges, and the omission of an operator would in general spoil the cancellation.

We performed the following additional tests. The sum of the poles for $k\sim m\alpha$ was calculated a second time from the behavior of the operators at $r\to0$ in $d$ dimensions, with exact rational arithmetic. The completeness of the operators was tested with finite random matrices that have the same commutation rules as $\sv\cdot\pv$, the potentials and the photon fields. The eigenvalue of the complete Hamiltonian with up to three photons was compared with the sum of all classes. If the momenta are scaled with a factor $\lambda$, the difference decreases as $\lambda^{8.97}$, whereas $\lambda^9$ is expected. For two particles with equal masses and opposite charges, in states with orbital angular momenta 3 to 5, the operators in coordinate space give the same energy of order $m\alpha^8$ as the direct application of the vertices to the wave function, within a relative accuracy of $10^{-12}$. The exchange of two photons between free electrons can be calculated without any expansion, and for small momenta it must agree with
the effective operators. We compared the terms of the relevant order for 24 sets of momenta, separately for the classes (c) to (f) and (h) of Fig.~\ref{fig:diag} and for all
components of the spins. The results agree within the accuracy of the comparison, which is between $10^{-5}$ and $10^{-3}$. Finally, the operators that contain the potentials of the
nucleus and of the electrons were evaluated a second time with a different method, directly in coordinate space. The two evaluations agree within $2\times10^{-7}$.

%======================================================================
\section{\texorpdfstring{Order $m\alpha^8$: radiative corrections}{Order m alpha8: radiative corrections}}\label{sec:rad}
%======================================================================

Radiative corrections contain photons that are emitted and absorbed by the same electron, and vacuum-polarization loops. At order $m\alpha^8$ they appear with
one and with two loops. From here on the powers of $\alpha$ are written explicitly.

\subsection{One loop}\label{sec:rad1}

There are four contributions with one loop. In three of them two photons with momenta of order $m$ are exchanged, either with the nucleus, Figs.~\ref{fig:diag}(m) and~\ref{fig:diag}(n), or between the electrons,
Figs.~\ref{fig:diag}(o) and~\ref{fig:diag}(p), and the loop is part of an electron line or of one of the photons. Such a process takes place at a single point and is again represented by contact interactions.

If both photons are exchanged with the nucleus, the interaction is
\begin{gather}
\delta H=\alpha(Z\alpha)^2\sum_a\Big[A\,\delta^3(r_a)+C\,i\sv_a\!\cdot\big(\pv_a\times\delta^3(r_a)\,\pv_a\big)\Big],\nonumber\\
A=4\pi\Big(\frac{139}{128}-\frac{\ln2}2\Big)+\frac{5\pi}{48}=9.618,\nonumber\\
C=\pi\Big(\frac{139}{384}+\frac{\ln2}6\Big)+\frac{5\pi}{576}=1.527.
\label{eq:AC}
\end{gather}
In both coefficients the first term is due to the self-energy and vertex corrections of the electron and the second one to the vacuum polarization. The coefficient $A$ is well known
from the Lamb shift of $S$ states~\cite{Eides2001}. The coefficient $C$ results from the same diagrams, expanded to second order in the momenta of the electron. For hydrogen it determines the
difference between the energies of the $nP_{3/2}$ and $nP_{1/2}$ states at order $\alpha(Z\alpha)^7$, which is $-C(1-1/n^2)$ in units of $\alpha(Z\alpha)^7m/\pi n^3$.
The part due to the vacuum polarization agrees with Ref.~\cite{Jentschura2006}. The part due to the self-energy is $-1.125$ for $n=2$. From the self-energy calculated
numerically without expansion in $Z\alpha$~\cite{JMS2001} we obtain $-1.14(2)$, in agreement with this value.

If the two photons are exchanged between the electrons, the same electron line, with its self-energy and vertex corrections, is combined with the line of the second electron, on which the photons can be absorbed in either order. The loop can be on either of the two electron lines, and the vacuum polarization in either photon is included as well. At small momenta of the electrons the
amplitude reduces to a spin--orbit and a tensor contact interaction of order $m\alpha^8$,
\begin{equation}
\begin{aligned}
\delta H_{ee}=\alpha^3\big[&C_{\rm so}\,i\sv_1\!\cdot\big(\pv_1\times\delta^3(r)\,\pv_1\big)\\
&+C_{\rm t}\,(\sv_1\!\cdot\!\nabla)(\sv_2\!\cdot\!\nabla)\,\delta^3(r)\big],\\
C_{\rm so}={}&15.26(1),\qquad C_{\rm t}=-5.57(1).
\end{aligned}
\label{eq:rad1ee}
\end{equation}
The coefficients result from the integration over the momentum of the exchanged photons, which was carried out numerically; the part linear in the anomalous moment, which is infrared divergent, is not included here but in Eq.~(\ref{eq:aeex}). With the values of Table~\ref{tab:contact} the spin--orbit term contributes 0.084~kHz to $\nuo$ and 0.167~kHz to $\nut$, and the tensor term 0.320 and $-0.128$~kHz. The sum is 0.404 and 0.039~kHz.

The uncertainties in Eq.~(\ref{eq:rad1ee}) are those of the numerical integration. We know of no other calculation of this interaction and therefore assign a larger uncertainty of 0.005~kHz to its contribution. We tested it in three ways. When the second electron is replaced by a heavy particle, the coefficient $C$ is recovered with a relative
accuracy of $2\times10^{-4}$. For $S$ waves the program reproduces the contact interactions of particles with equal and with different masses that were obtained earlier with the operator generator
(Table~\ref{tab:tests}). Finally, the electron line fulfills the Ward identity for finite momenta of the external electron.

The fourth contribution is the effect of the anomalous magnetic moment, $a_e=\alpha/2\pi$, on the exchange of two photons at order $m\alpha^7$, Fig.~\ref{fig:diag}(q). The interaction~(\ref{eq:HQ}) corresponds to the value $g=2$ of the $g$ factor. The terms linear in $a_e$ were obtained with the operator generator. In atomic units and in units of $a_e\,m\alpha^7$ they are
\begin{equation}
\begin{aligned}
\delta H_{ee}'={}&i\sv_1\!\cdot\Big(\pv_1\times\Big[C_{\rm so}'\,\delta^3(r)-\frac2{3\pi r^3}\Big]\pv_1\Big)\\
&+(\sv_1\!\cdot\!\nabla)(\sv_2\!\cdot\!\nabla)\Big[C_{\rm t}'\,\delta^3(r)-\frac1{2\pi r^3}\Big],\\
C_{\rm so}'={}&\frac{64}3+\frac83\ln\alpha+\frac{16}3\ln(Z\alpha)^{-2},\\
C_{\rm t}'={}&{-}\frac{55}9+2\ln\alpha-\frac43\ln(Z\alpha)^{-2},
\end{aligned}
\label{eq:aeex}
\end{equation}
with $1/r^3$ regularized as in Eq.~(\ref{eq:HQ}). The logarithm of $Z\alpha$ results from the photons with $k\sim m\alpha^2$; the poles in $\epsilon$ cancel again. This interaction contributes $0.304$~kHz to $\nuo$ and $-0.013$~kHz to $\nut$. In addition, the spin-independent interaction that results from the exchange of two photons at order $m\alpha^5$, in atomic units and in units of $m\alpha^5$,
\begin{equation}
H_{\rm ex}=-\frac7{6\pi r^3},
\label{eq:Hex5}
\end{equation}
acts in second order together with the part of $H_{\rm fs}$ that is linear in $a_e$. The photons with $k\sim m\alpha^2$ that are exchanged between the electrons contribute only 0.001~kHz. The sum of the four contributions is $1.505(5)$~kHz for $\nuo$ and $-0.020(5)$~kHz for $\nut$. The latter is small
because the contributions of the nucleus in first and in second order nearly cancel.

\subsection{Two loops}\label{sec:rad2}

In the contributions with two loops only one photon is exchanged with the nucleus or between the electrons, Fig.~\ref{fig:diag}(r), and its momentum is small compared with $m$. They are therefore determined by the
anomalous magnetic moment of the electron and by the slopes of the form factors and of the vacuum polarization at zero momentum transfer, which are known
analytically~\cite{JCP2005}. Together with the products of two one-loop terms (Appendix~\ref{app:ops}) they lead to the contact interaction
\begin{align}
\delta H={}&\frac{\alpha^3}\pi\Big\{Z\Big[0.3252+\frac13\,\ln(Z\alpha)^{-2}\Big]\nonumber\\
&\qquad\times\sum_ai\sv_a\!\cdot\big(\pv_a\times\delta^3(r_a)\,\pv_a\big)\nonumber\\
&-\Big[5.1653+\frac83\,\ln(Z\alpha)^{-2}\Big]\,i\sv_1\!\cdot\big(\pv_1\times\delta^3(r)\,\pv_1\big)\nonumber\\
&+\Big[1.0313+\frac23\,\ln(Z\alpha)^{-2}\Big]\nonumber\\
&\qquad\times(\sv_1\!\cdot\!\nabla)(\sv_2\!\cdot\!\nabla)\,\delta^3(r)\Big\}.
\label{eq:twoloop}
\end{align}
The logarithms come from the product of the anomalous moment and the one-loop self-energy. For the interaction between the electrons they are canceled by the logarithms in the contribution of the anomalous moment to
the two-photon exchange described above.

The Lamb shift of $S$ states is determined by the contact interaction with the nucleus
\begin{equation}
H_{\rm Lamb}=Z\alpha^2\Big[\frac43\ln(Z\alpha)^{-2}+\frac{38}{45}+0.5389\,\frac\alpha\pi\Big]\sum_a\delta^3(r_a),
\label{eq:HL}
\end{equation}
where the last term is due to two loops~\cite{Eides2001}. In second order the largest contribution, $-0.312$~kHz for $\nut$, results from the one-loop part of $H_{\rm Lamb}$ in combination with the part of $H_{\rm fs}$ that is linear in $a_e$. The two-loop part of $H_{\rm Lamb}$, the photons with $k\sim m\alpha^2$, and the terms of order $m\alpha^6$ that are proportional to $a_e^2$ or to the two-loop part of $a_e$ are smaller than 0.1~kHz.
The sum of all contributions with two loops is $-0.092$~kHz for $\nuo$ and $-0.096$~kHz for $\nut$. The part that is due to the interaction with the nucleus can be tested in hydrogen. It
reproduces exactly the known difference between the $nP_{3/2}$ and $nP_{1/2}$ states at order $\alpha^2(Z\alpha)^6$ for $n=2$ to 5~\cite{Jentschura2006}.

\subsection{\texorpdfstring{Complete correction of order $m\alpha^8$}{Complete correction of order m alpha8}}

The sum of the contributions of Secs.~\ref{sec:ex} and~\ref{sec:rad} is
\begin{equation}
\delta\nuo=3.910(11)~{\rm kHz},\qquad\delta\nut=-1.725(9)~{\rm kHz}.
\label{eq:a8}
\end{equation}
For the larger interval this is more than twice the previous estimate, 1.7~kHz~\cite{PY2011}, for the smaller one it is of the same size.

%======================================================================
\section{Smaller contributions}\label{sec:small}
%======================================================================

\subsection{\texorpdfstring{Order $m\alpha^9$}{Order m alpha9}}\label{sec:a9}

The largest terms of order $m\alpha^9$ contain the square of $\ln(Z\alpha)^{-2}\approx8.5$. They are due to a photon with an energy between $m\alpha^2$ and $m$ that is emitted and absorbed by an electron in
the field of the nucleus. One logarithm results from the integration over the energy of the photon, the other one from the integration over the momentum of the electron. The coefficients follow from the relativistic
corrections to the wave function at small distances from the nucleus, and the result is the contact interaction
\begin{align}
\delta H={}&\alpha(Z\alpha)^3\ln^2(Z\alpha)^{-2}\sum_a\Big[-\delta^3(r_a)\nonumber\\
&\quad+\frac2{45}\,i\sv_a\!\cdot\big(\pv_a\times\delta^3(r_a)\,\pv_a\big)\Big].
\label{eq:ln2}
\end{align}
The first term is the well-known squared logarithm in the Lamb shift of $S$ states. The second one corresponds to the $P$ states of hydrogen, for which we find the
coefficients $-\frac{29}{60}(1-1/n^2)$ for $nP_{1/2}$ and $-\frac{19}{36}(1-1/n^2)$ for $nP_{3/2}$ in units of $\alpha(Z\alpha)^8\ln^2(Z\alpha)^{-2}m/\pi n^3$. In helium the two terms together contribute
$-0.050$~kHz to $\nuo$ and 0.074~kHz to $\nut$.

The other terms of this order have not been calculated. From the self-energy of hydrogenlike ions, which is known without expansion in $Z\alpha$~\cite{JMS2001}, one can estimate that all one-loop
corrections of this order in the field of the nucleus amount to $-0.036(1)$ and $0.067(1)$~kHz, close to the squared logarithms alone. The squared logarithm in the interaction between the electrons is smaller than 0.02~kHz if
it is estimated by scaling the logarithmic part of the $m\alpha^7$ correction. We assign an uncertainty of 0.025~kHz to the terms of higher order. It is the quadratic sum of this limit and of the difference between the two values for the nucleus, which is at most 0.014~kHz. The terms without a squared logarithm in the interaction between the electrons have not been estimated separately.

\subsection{Nuclear size}\label{sec:size}

The charge radius of the nucleus, $r_c=1.6786(12)$~fm~\cite{Krauth2021,Pachucki2024}, modifies the Coulomb potential and the spin--orbit interaction near the nucleus,
\begin{align}
\delta H={}&\frac{2\pi}3Z\alpha\,r_c^2\sum_a\Big[\delta^3(r_a)\nonumber\\
&\quad+\frac{1}{4m^2}\,i\sv_a\!\cdot\big(\pv_a\times\delta^3(r_a)\,\pv_a\big)\Big].
\label{eq:size}
\end{align}
The two terms contribute $0.0358(1)$~kHz to $\nuo$ and $0.0096(1)$~kHz to $\nut$, about twice as much as the estimate given in Ref.~\cite{PY2011}.

%======================================================================
\section{Results}\label{sec:results}
%======================================================================

\subsection{Comparison with the measurements}

\begin{table}[t]
\caption{Fine structure of the $2\,^3P$ level of $^4$He in kHz with the CODATA 2022 constants. The first row contains all terms that are proportional to powers of $a_e$ in
Eq.~(\ref{eq:Hfs}), the other rows only the power of $\alpha$ given.}
\label{tab:final}
\begin{ruledtabular}
\begin{tabular}{lrr}
Contribution & $\nuo$ & $\nut$\\
\colrule
$\avg{H_{\rm fs}}$ & $29\,618\,418.757(9)\phantom{0}$ & $2\,297\,717.834(1)\phantom{0}$\\
$m\alpha^6$ & $-1\,556.053(3)\phantom{0}$ & $-6\,528.068(4)\phantom{0}$\\
$m\alpha^6(m/M)$ & $-9.846(3)\phantom{0}$ & $8.822(3)\phantom{0}$\\
$m\alpha^7$ & $98.329(1)\phantom{0}$ & $-20.383(1)\phantom{0}$\\
$m\alpha^7(m/M)$ & $0.036(10)$ & $0.032(10)$\\
$m\alpha^8$ & $3.910(11)$ & $-1.725(9)\phantom{0}$\\
$m\alpha^9$ & $-0.050(25)$ & $0.074(25)$\\
Nuclear size & $0.0358(1)$ & $0.0096(1)$\\
\colrule
Theory, this work & $29\,616\,955.119(31)$ & $2\,291\,176.597(29)$\\
Theory of 2011~\cite{PY2011} & $29\,616\,952.29(170)$ & $2\,291\,178.91(170)$\\
Experiment~\cite{Heydari2024,Kato2018} & $29\,616\,955.018(60)$ & $2\,291\,176.590(25)$\\
\end{tabular}
\end{ruledtabular}
\end{table}

\begin{figure}[t]
\centering
\includegraphics[width=\columnwidth]{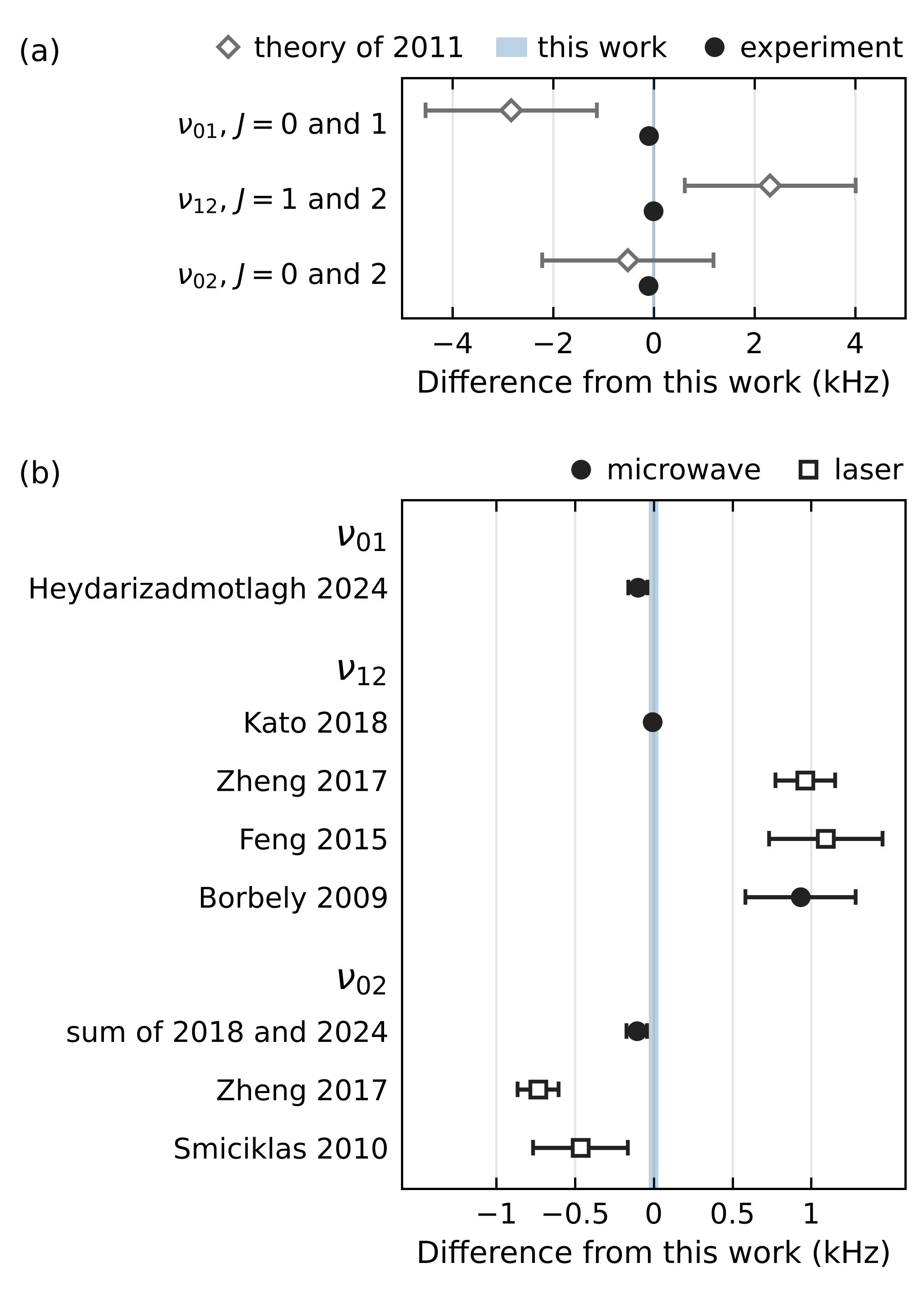}
\caption{Theory and experiment relative to the theory of this work, whose uncertainty is indicated by the band. (a)~Theory of 2011~\cite{PY2011} and the most precise measurements~\cite{Heydari2024,Kato2018}, for $\nus$ the sum of the two measured
intervals. (b)~All measurements of Table~\ref{tab:exp} on a larger scale.}
\label{fig:cmp}
\end{figure}

Table~\ref{tab:final} contains all contributions to the two intervals. The sums are
\begin{equation}
\begin{aligned}
\nuo&=29\,616\,955.12(3)~{\rm kHz},\\
\nut&=2\,291\,176.60(3)~{\rm kHz},\\
\nus&=31\,908\,131.72(3)~{\rm kHz}.
\end{aligned}
\label{eq:res}
\end{equation}
Compared with the previous theory~\cite{PY2011}, $\nuo$ is larger by 2.83~kHz and $\nut$ is smaller by 2.31~kHz. Both changes are less than twice the uncertainty given there, 1.7~kHz, which is now reduced by a factor of more than 50 [Fig.~\ref{fig:cmp}(a)]. The differences
from the most precise measurements~\cite{Heydari2024,Kato2018},
\begin{equation}
\begin{aligned}
\nuo({\rm theory})-\nuo({\rm experiment})&=0.10(7)~{\rm kHz},\\
\nut({\rm theory})-\nut({\rm experiment})&=0.01(4)~{\rm kHz},
\end{aligned}
\label{eq:diff}
\end{equation}
amount to 1.5 and 0.2 standard deviations.

The comparison depends strongly on the changes of the lower orders. Without the contact term~(\ref{eq:missing}) the theoretical value of $\nuo$ would be too large by 1.46(7)~kHz, 22 times the uncertainty. With the
previous value of the mass polarization, the difference would be $-0.02(7)$~kHz for $\nuo$, but for $\nut$ it would increase to 0.33(4)~kHz, more than eight times the uncertainty.

\begin{table}[t]
\caption{Measured intervals with an uncertainty below 0.4~kHz and their difference from the theory of this work in kHz. The last column is the difference divided by the combined uncertainty. MW: microwave, L: laser spectroscopy.}
\label{tab:exp}
\begin{ruledtabular}
\begin{tabular}{llrrr}
 & Measurement & Result & \multicolumn{2}{c}{Theory $-$ exp.}\\
\colrule
$\nuo$ & MW 2024~\cite{Heydari2024} & $29\,616\,955.018(60)$ & $0.101(67)$ & $1.5$\\
\colrule
$\nut$ & MW 2018~\cite{Kato2018} & $2\,291\,176.590(25)$ & $0.007(38)$ & $0.2$\\
 & L 2017~\cite{Zheng2017} & $2\,291\,177.56(19)$ & $-0.96(19)$ & $5.0$\\
 & L 2015~\cite{Feng2015} & $2\,291\,177.69(36)$ & $-1.09(36)$ & $3.0$\\
 & MW 2009~\cite{Borbely2009} & $2\,291\,177.53(35)$ & $-0.93(35)$ & $2.7$\\
\colrule
$\nus$ & MW, sum~\cite{Heydari2024,Kato2018} & $31\,908\,131.608(65)$ & $0.108(72)$ & $1.5$\\
 & L 2017~\cite{Zheng2017} & $31\,908\,130.98(13)$ & $0.74(13)$ & $5.5$\\
 & L 2010~\cite{Smiciklas2010} & $31\,908\,131.25(30)$ & $0.47(30)$ & $1.5$\\
\end{tabular}
\end{ruledtabular}
\end{table}

Table~\ref{tab:exp} and Fig.~\ref{fig:cmp}(b) contain all measurements with an uncertainty below 0.4~kHz. The laser-spectroscopic results of Refs.~\cite{Feng2015,Zheng2017} deviate from the theory and from the recent microwave
measurements in the same way: in the more accurate measurement~\cite{Zheng2017} $\nut$ is larger than the theoretical value by 0.96(19)~kHz and $\nus$ is smaller by 0.74(13)~kHz. The reason is not known. A systematic
effect found recently, which is due to the selection of the detected atoms by their position, shifts the frequencies of the $2\,^3S$--$2\,^3P$ transitions measured in an atomic beam by 55~kHz~\cite{Wen2025,Tang2025}, but it does not explain the disagreement: being caused by the recoil of the atoms, it is proportional to the square of the transition frequency and
would change $\nus$ by only about 0.01~kHz. The older microwave result for $\nut$~\cite{Borbely2009}
needs a correction that was found in Ref.~\cite{Kato2018}, after which it agrees with the new measurement. The value of $\nus$ from Ref.~\cite{Smiciklas2010} is compatible with the theory
within 1.5 standard deviations.

It is instructive to consider also the individual levels. Their energies $E_J$ relative to the centroid, which is defined by $E_0+3E_1+5E_2=0$, follow from the two intervals,
\begin{equation}
\begin{aligned}
E_0&=\tfrac19\,(8\,\nuo+5\,\nut),\\
E_1&=\tfrac19\,(-\nuo+5\,\nut),\\
E_2&=-\tfrac19\,(\nuo+4\,\nut).
\end{aligned}
\label{eq:levels}
\end{equation}
Only the intervals are measured, not the energies of the individual levels. If we insert the measured intervals~\cite{Heydari2024,Kato2018} into Eq.~(\ref{eq:levels}), we obtain the experimental values in Table~\ref{tab:levels}. The theoretical contributions of Table~\ref{tab:final} are converted in the same way.
Theory and experiment differ by 0.09(6)~kHz for $J=0$ and by $-0.01(2)$ and $-0.01(2)$~kHz for $J=1$ and 2. Spin--orbit and tensor interactions both shift the level with $J=0$ most. The contact term~(\ref{eq:missing}), for example, moves it by $-1.41$~kHz and the
other two levels by $-0.05$ and 0.31~kHz. The interval $\nuo$, to which this level belongs, is therefore the most sensitive test of the contact interactions between the
electrons. The comparison with the measurement tests its $m\alpha^8$ correction to 2\%.

\begin{table*}[t]
\caption{Energies of the three levels relative to their centroid in kHz, Eq.~(\ref{eq:levels}). The theory is the sum of all contributions above it; the indented rows are parts of the preceding ones. The experimental energies follow from the measured intervals~\cite{Heydari2024,Kato2018}. The contact term is that of Eq.~(\ref{eq:missing}). The uncertainties follow from those of the two intervals, treated as independent; where none is given, it is smaller than 0.001~kHz.}
\label{tab:levels}
\begin{ruledtabular}
\begin{tabular}{lrrr}
 & $J=0$ & $J=1$ & $J=2$\\
\colrule
$\avg{H_{\rm fs}}$ & $27\,603\,993.247(8)\phantom{0}$ & $-2\,014\,425.510(1)\phantom{0}$ & $-4\,312\,143.344(1)\phantom{0}$\\
$m\alpha^6$ & $-5\,009.862(3)\phantom{0}$ & $-3\,453.810(2)\phantom{0}$ & $3\,074.258(2)\phantom{0}$\\
$m\alpha^6(m/M)$ & $-3.851(3)\phantom{0}$ & $5.995(2)\phantom{0}$ & $-2.827(1)\phantom{0}$\\
$m\alpha^7$ & $76.079(1)\phantom{0}$ & $-22.249(1)\phantom{0}$ & $-1.866(1)\phantom{0}$\\
\quad contact term & $-1.407\phantom{(00)}$ & $-0.048\phantom{(00)}$ & $0.310\phantom{(00)}$\\
$m\alpha^7(m/M)$ & $0.050(10)$ & $0.014(6)\phantom{0}$ & $-0.018(5)\phantom{0}$\\
$m\alpha^8$ & $2.517(11)$ & $-1.393(5)\phantom{0}$ & $0.332(4)\phantom{0}$\\
\quad exchange & $1.326(10)$ & $-1.171(5)\phantom{0}$ & $0.438(4)\phantom{0}$\\
\quad one loop & $1.327(5)\phantom{0}$ & $-0.178(3)\phantom{0}$ & $-0.158(2)\phantom{0}$\\
\quad two loops & $-0.135\phantom{(00)}$ & $-0.043\phantom{(00)}$ & $0.053\phantom{(00)}$\\
$m\alpha^9$ & $-0.003(26)$ & $0.047(14)$ & $-0.027(11)$\\
Nuclear size & $0.037\phantom{(00)}$ & $0.001\phantom{(00)}$ & $-0.008\phantom{(00)}$\\
\colrule
Theory, sum & $27\,599\,058.215(32)$ & $-2\,017\,896.904(16)$ & $-4\,309\,073.501(13)$\\
Experiment~\cite{Heydari2024,Kato2018} & $27\,599\,058.122(55)$ & $-2\,017\,896.896(15)$ & $-4\,309\,073.486(13)$\\
\colrule
Theory $-$ experiment & $0.093(64)$ & $-0.007(23)$ & $-0.014(19)$\\
\end{tabular}
\end{ruledtabular}
\end{table*}

\subsection{Fine-structure constant}

We determine $\alpha$ from the interval $\nus$ between the levels with $J=0$ and 2. It is the largest of the three intervals, and it does not contain the level with $J=1$, so that the large contributions of the $^1P$ states in Table~\ref{tab:a6} cancel. For
the measured value we take the sum of the most precise results for $\nuo$~\cite{Heydari2024} and $\nut$~\cite{Kato2018}, $31\,908\,131.608(65)$~kHz. At a fixed Rydberg constant $\nus$ is proportional to $\alpha^{2.0005}$, so that the relative uncertainty of $\alpha$ is half that of
the interval. We set the theoretical value in Eq.~(\ref{eq:res}) equal to the measured one and obtain
\begin{equation}
\alpha^{-1}=137.035\,999\,41(14)(7),
\label{eq:alpha}
\end{equation}
where the first uncertainty is that of the measurements and the second one that of the theory. With the total uncertainty the result is $\alpha^{-1}=137.035\,999\,41(15)$, which corresponds to a relative accuracy of $1.1\times10^{-9}$.

The two measured intervals can also be used separately. They yield
\begin{equation}
\begin{aligned}
\alpha^{-1}&=137.035\,999\,41(14)(7)&&\text{from }\nuo,\\
\alpha^{-1}&=137.035\,999\,4(8)(9)&&\text{from }\nut.
\end{aligned}
\label{eq:alphasep}
\end{equation}
The second value is seven times less accurate, because $\nut$ is 13 times smaller than $\nuo$, while the uncertainty of the theory is the same. The average of the two values, weighted with the inverse squares of their total uncertainties, is $137.035\,999\,41(15)$, in agreement with Eq.~(\ref{eq:alpha}).

The value~(\ref{eq:alpha}) agrees with that of CODATA 2022, $137.035\,999\,177(21)$~\cite{CODATA2022}, within 1.5 standard deviations. The previous determination from helium, $137.035\,999\,55(373)$~\cite{PY2011}, was less accurate by a factor of 24.

The recoil of atoms~\cite{Parker2018,Morel2020} and the magnetic moment of the electron~\cite{Fan2023} give values of $\alpha$ that are more accurate by about one order of magnitude. The value from helium is
nevertheless of interest, since it is obtained from a different system and by a different method. It tests the QED of a two-electron atom at a level where the corrections of order $m\alpha^8$ are essential.

\subsection{Uncertainty and tests}\label{sec:tests}

The uncertainty of the theory, 0.031~kHz for $\nuo$ and 0.029~kHz for $\nut$, is mainly due to the uncalculated terms of order $m\alpha^9$ (0.025~kHz). For $\nus$ we take 0.031~kHz. The other uncertainties in Table~\ref{tab:final} are those of the numerical calculation, except for the leading order, where the uncertainty is that of $\alpha$, and for the order $m\alpha^7(m/M)$, where it covers the neglected terms.

Many contributions were calculated here for the first time, and the accuracy of the result depends on the correctness of a large number of operators. We therefore summarize what has been tested. The orders $m\alpha^6$ and
$m\alpha^7$ agree with the literature except for the three contributions discussed in Secs.~\ref{sec:a6} and~\ref{sec:contact}. In order $m\alpha^8$ the operators without radiative loops were compared with exact scattering
amplitudes of free electrons, and the radiative interactions with the nucleus reproduce the known results for hydrogen. The most important tests are collected in Table~\ref{tab:tests}. Those results of the operator generator
that could be derived in a second, independent way agree in all coefficients (Sec.~\ref{sec:gen}).

\begin{table}[t]
\caption{Tests of the calculation. For hydrogen the coefficients of the difference between the $2P_{3/2}$ and $2P_{1/2}$ states are given in the usual units of the respective order. In the row $\alpha(Z\alpha)^6$ the vacuum polarization, $\frac1{20}$, has been added to the self-energy of Ref.~\cite{JMS2001}. The second value was obtained from ($^a$)~the
Dirac equation, ($^b$)~the operators for $k\sim m\alpha$, ($^c$)~the amplitude in the Coulomb gauge, ($^d$)~the operator generator, or was taken from the literature. Values without uncertainty are exact or accurate to all digits shown.}
\label{tab:tests}
\begin{ruledtabular}
\begin{tabular}{lrr}
Quantity & This work & Second value\\
\colrule
\multicolumn{3}{l}{\textit{Order $m\alpha^6(m/M)$}}\\
$\nus$, limit $Z\to\infty$ & $0.033\,25(2)$ & $0.033\,274^a$\\
Centroid, singlet states & $1.197\,12(1)$ & $1.197\,09(10)$~\cite{PYP2017}\\
\colrule
\multicolumn{3}{l}{\textit{Order $m\alpha^7$}}\\
Hydrogen, $\alpha(Z\alpha)^6$ & $0.545\,52$ & $0.545\,54(1)$~\cite{JMS2001}\\
Hydrogen hfs, linear in $a_e$ & $-0.017\,130$ & $-0.017\,130^a$\\
Hydrogen recoil, logarithm & $-0.4375$ & $-0.432(7)$~\cite{YS2016}\\
Hydrogen recoil, constant & $0.7195(4)$ & $0.720(25)$~\cite{YS2016}\\
\colrule
\multicolumn{3}{l}{\textit{Order $m\alpha^8$}}\\
Pole of $H_{\rm H}$, spin--orbit & $\frac{7\pi}{24}$ & $\frac{7\pi}{24}^b$\\[2pt]
Pole of $H_{\rm H}$, tensor & $-\frac{23\pi}{240}$ & $-\frac{23\pi}{240}^b$\\[2pt]
Constant in $H_{\rm H}$, spin--orbit & $5.6262$ & $5.71(16)^c$\\
Constant in $H_{\rm H}$, tensor & $1.1644$ & $1.16(2)^c$\\
One loop, electrons, $S$ wave & $-2.4064(1)$ & $-2.4065^d$\\
Hydrogen, $\alpha(Z\alpha)^7$ & $-1.125$ & $-1.14(2)$~\cite{JMS2001}\\
Hydrogen, $\alpha^2(Z\alpha)^6$ & $-0.134\,82$ & $-0.134\,82$~\cite{Jentschura2006}\\
\end{tabular}
\end{ruledtabular}
\end{table}

Two contributions could not be compared with any other calculation. These are the contact interactions between the electrons with one radiative loop, Eq.~(\ref{eq:rad1ee}), and with two loops,
Eq.~(\ref{eq:twoloop}). For $\nuo$ they amount to $0.404(5)$ and $-0.028$~kHz (without the logarithms). An independent calculation of these terms and of the mass polarization effect~(\ref{eq:pol}) would be valuable.

%======================================================================
\section{Conclusions}
%======================================================================

We have calculated the correction of order $m\alpha^8$ to the fine structure of the $2\,^3P$ level of helium and thus removed what had been the main limitation of the theory for fifteen years. The
largest contributions are the exchange of photons between the electrons and the radiative corrections with one loop. An independent calculation of the lower orders has led to an additional contact term of order $m\alpha^7$ and to different values of two second-order contributions of order $m\alpha^6$.

These results were made possible by the generator of effective operators developed by one of us (A.~M.). The number of operators in this order is too large for a derivation by hand, and the algorithmic derivation also
revealed the contact term that had been overlooked. The generator is not restricted to helium. It can be applied to other systems of a few particles for which the measurements are more accurate than the theory.

The theory now has an uncertainty of 0.03~kHz, half of that of the best measurement of $\nuo$. It differs from the two measured
intervals by 1.5 and 0.2 standard deviations. Their sum yields the fine-structure constant with a relative uncertainty of $1.1\times10^{-9}$.

A further improvement requires the corrections of order $m\alpha^9$ with one radiative loop. On the experimental side an independent measurement of the interval between $J=0$ and 2 with an accuracy of 0.1~kHz would resolve the
disagreement between the microwave and the laser measurements. For this interval, the largest one, the interference of neighboring resonances is smallest. The methods of this work can also be applied to light helium-like ions, in which the
corrections of higher order are enhanced by powers of the nuclear charge.

\begin{acknowledgments}
An AI system (Claude Opus 5.5, Claude Opus 5.6, and Claude Fable 5.2, Anthropic) assisted in the calculations under the strict supervision of the authors. The authors have verified the results and take full responsibility for the content of this article.
\end{acknowledgments}

\paragraph*{Data availability.} The data that support the findings of this article are available from the authors upon reasonable request.

%======================================================================
\appendix
\section{Numerical methods and recoil}\label{app:num}
%======================================================================

\paragraph*{Wave functions.} The $2\,^3P$ state is expanded in exponential functions of all distances between the particles~\cite{Korobov2000},
\begin{equation}
\vec\phi=\sum_{n=1}^Nu_n\big[\rv_1\,e^{-a_nr_1-b_nr_2-c_nr}-(1\leftrightarrow2)\big],
\end{equation}
where the three components of $\vec\phi$ are the degenerate states. With $N=1000$ functions and an infinitely heavy nucleus the energy is $-2.133\,164\,190\,779\,26$~a.u., which differs from the exact value by $2\times10^{-14}$. The
intermediate states of the second-order terms are expanded in up to 1490 functions of the same type, in part multiplied by $1/r_1$, $\ln r_1$, $\ln r_2$, $1/r$, $\ln r$ or $(r_1^2-r_2^2)^2/r^3$. The last factor is equal to $4(\rv\cdot\vec R)^2/r^3$ with $\vec R=(\rv_1+\rv_2)/2$ and generates the component with relative angular momentum 3 mentioned in Sec.~\ref{sec:a6}. The operators $p_a^4$ and $\delta^3(r_a)$ are replaced by less singular ones with the help of the Schr\"odinger equation. The two terms of Eq.~(\ref{eq:E6}) change by at most 0.003~kHz if $N$ is increased from 700 to 1000, and by less than 0.001~kHz if the number of intermediate $^3P$ functions is increased from 1184 to 1490. The contributions of the other symmetries are converged within about 0.001~kHz. For the recoil corrections and the order $m\alpha^7$, which are much smaller, $N\le700$ is sufficient. For the photons with
$k\sim m\alpha^2$ the integral over the photon energy is calculated along a path in the complex plane that avoids the pole of the state $2\,^3S$.

\paragraph*{Hylleraas functions.} The perturbed wave function that is needed for the instantaneous exchange at order $m\alpha^8$, $\delta\phi=G'H^{(4)}\phi$, is singular at $r\to0$ and at the nucleus. Its singular part follows from the Schr\"odinger equation and is separated. The remainder and the function $\phi$ are expanded in products of a tensor with Hylleraas functions,
\begin{equation}
r_1^{\,i}\,r_2^{\,j}\,r^{\,k}\,e^{-\alpha r_1-\beta r_2},\qquad i+j+k\le\Omega,
\label{eq:hyl}
\end{equation}
for $\delta\phi$ also multiplied by $\ln r$, $\ln r_1$ or $\ln r_2$, with several pairs of the parameters $\alpha$ and $\beta$. The function $\phi$ satisfies the cusp conditions at $r=0$ and at the nucleus exactly. For $\Omega$ between 7 and 9 the contribution of the instantaneous exchange to $\nuo$ and $\nut$ changes by 0.004 and 0.010~kHz, and other parameters, integration points or functions $\phi$ change it by at most 0.003~kHz. We assign to it uncertainties of 0.002 and 0.005~kHz.

\paragraph*{Other operators of order $m\alpha^8$.} The part of the retardation in which the electrons are influenced only by the nucleus while the photon is exchanged is also calculated with the functions~(\ref{eq:hyl}). For the other operators, except for the instantaneous exchange, $\phi$ is expanded in 300 exponential functions, which give the energy with an error of $3\times10^{-11}$~a.u. The integral over $r$ is calculated last, and the leading coefficients of the integrand for $r\to0$ are set to their exact values. The intermediate $^3P$, $^1P$, $^3D$, $^1D$, and $^3F$ states of the second-order terms are expanded in three bases with up to 1344 functions. The results from the three bases differ by at most 0.014~kHz for $\nuo$ and 0.005~kHz for $\nut$. Together with the fit at small $r$ this leads to the uncertainties of Eq.~(\ref{eq:nr}).

\paragraph*{Mass polarization.} The second program for the contribution~(\ref{eq:pol}) uses products of functions of $r_1$ and $r_2$ and of spherical harmonics. The operators $p_a^4$ and $\delta^3(r_a)$ act directly on them. The two programs agree within 0.014~kHz for $\nuo$ and 0.001~kHz for
$\nut$, which is the accuracy of the extrapolation in the angular momentum. With the regularized operators of Ref.~\cite{PYP2016} the
complete recoil correction to the combination of $H_{\rm fs}$ with the spin-independent parts of $H^{(4)}$ is $-1.453(5)$ and $-0.889(2)$~kHz, compared with $-1.455(1)$ and $-0.888(1)$~kHz from our operators. The published values for the fine structure would require about $-1.57$ and $-0.57$~kHz if their part quadratic in $H_{\rm fs}$ is the same as ours. A third calculation with the Hylleraas functions~(\ref{eq:hyl}) and with $H^{(4)}$ in the form~(\ref{eq:reg4}) gives, without $a_e$, $-3.531(1)$ and $-2.189(1)$~kHz, and the first program gives $-3.529$ and $-2.187$~kHz.

\paragraph*{Recoil of order $m\alpha^7$.} The change of the terms of Table~\ref{tab:a7} by the reduced mass and by the mass polarization is calculated numerically. The radiative corrections to the last line of Eq.~(\ref{eq:Hfs}) and the exchange of photons with $k\gg m\alpha^2$ between the
electrons and the nucleus lead, in atomic units and in units of $m\alpha^7$, to the interactions
\begin{equation}
\begin{aligned}
\delta H={}&2Z\,\frac mM\Big[\frac{61}{360}+\frac13\ln(Z\alpha)^{-2}\Big]\\
&\quad\times\sum_ai\sv_a\!\cdot\big(\pv_a\times\delta^3(r_a)\,\vec P\big)\\
&+Z^2\,\frac mM\sum_ai\sv_a\!\cdot\Big(\pv_a\times\Big\{\Big[\frac{13}{18}+\frac16\ln\alpha\\
&\qquad+\frac23\ln(Z\alpha)^{-2}\Big]\delta^3(r_a)-\frac1{24\pi r_a^3}\Big\}\,\pv_a\Big),
\end{aligned}
\label{eq:Hex}
\end{equation}
with $1/r_a^3$ regularized as in Eq.~(\ref{eq:HQ}). In second order with $H_{\rm fs}$ one has to add the spin-independent recoil interaction that is known from the order
$(Z\alpha)^5m^2/M$ in hydrogen; in atomic units it is
\begin{equation}
\begin{aligned}
\delta H={}&Z^2\,\frac mM\sum_a\Big\{\Big[\frac{41}9-\frac{14}3\ln Z\\
&+\frac13\ln(Z\alpha)^{-2}\Big]\delta^3(r_a)-\frac7{6\pi r_a^3}\Big\}.
\end{aligned}
\label{eq:H5rec}
\end{equation}
The photons with $k\sim m\alpha^2$ contribute $(m/M)(2ZE_1+3ZE_2)$, where $E_1$ and $E_2$ are the two parts of their contribution in Table~\ref{tab:a7}, in which $H_{\rm fs}$ perturbs the atom ($E_1$) or modifies the current of the electrons ($E_2$). The contributions to $\nuo$ and $\nut$ in kHz are
$-0.059$ and $-0.004$ from the reduced mass, $0.071(1)$ and $0.008(2)$ from the mass polarization, $0.001$ and $0.001$ from the radiative corrections, $0.018$ and $0.035$ from the second term of Eq.~(\ref{eq:Hex}), $0.016$ and $-0.014$ from Eq.~(\ref{eq:H5rec}), and $-0.010$ and $0.006$ from
the photons with $k\sim m\alpha^2$. The uncertainty of the sum, Eq.~(\ref{eq:rec7}), covers also the terms with $a_e$ in the recoil operators, which were not included.

%======================================================================
\section{\texorpdfstring{Operators of order $m\alpha^8$}{Operators of order m alpha8}}\label{app:ops}
%======================================================================

As in Sec.~\ref{sec:ex} we set $m=1$ and omit the powers of $\alpha$.

\paragraph*{FW Hamiltonian.} We write $\Pi=\sv\cdot(\pv-e\vec A)$ and $F=ie\,\sv\cdot\vec E$, which contain the magnetic and the electric field. Through order $m\alpha^8$ the FW Hamiltonian is
\begin{equation}
\begin{aligned}
H_{\rm FW}={}&eA^0+\frac{\Pi^2}2-\frac18\big(\Pi^4+[\Pi,F]\big)+\frac{\Pi^6}{16}-\frac{F^2}8\\
&+\frac{11}{128}\big(\Pi^3F-F\,\Pi^3\big)-\frac1{128}\big(\Pi^2F\,\Pi-\Pi F\,\Pi^2\big)\\
&-\frac5{128}\,\Pi^8-\frac{69}{1024}\,\big(\Pi^5F-F\,\Pi^5\big)\\
&-\frac7{1024}\,\big(\Pi^4F\,\Pi-\Pi F\,\Pi^4\big)\\
&-\frac9{512}\,\big(\Pi^3F\,\Pi^2-\Pi^2F\,\Pi^3\big)\\
&+\frac1{16}\,\big\{\Pi^2,F^2\big\}+\frac18\,F\,\Pi^2F\\
&+\frac1{32}\,\big[(\Pi F)^2+(F\,\Pi)^2\big]+\frac i{32}\,[F,\partial_tF].
\end{aligned}
\label{eq:HFW}
\end{equation}

\paragraph*{Charge and current.} The terms linear in the field of a photon determine $\rho_a$ and $\vec j_a$ in Eq.~(\ref{eq:H10}). For a free electron with the initial and final momenta $\pv$ and $\pv\,'$ they can be summed up,
\begin{equation}
\begin{aligned}
\rho&=NN'\Big[1+\frac{\sv\cdot\pv\,'\;\sv\cdot\pv}{(\varepsilon'+1)(\varepsilon+1)}\Big],\\
\vec j&=NN'\Big[\frac{\sv\;\sv\cdot\pv}{\varepsilon+1}+\frac{\sv\cdot\pv\,'\;\sv}{\varepsilon'+1}\Big],
\end{aligned}
\label{eq:rhoj}
\end{equation}
with $\varepsilon=\sqrt{1+p^2}$ and $N=\sqrt{(\varepsilon+1)/2\varepsilon}$. The expansion in the momenta begins with Eq.~(\ref{eq:jnr}). The instantaneous exchange requires the terms of $\rho_1\rho_2$ and of $\vec j_1\cdot\vec j_2$ with six momenta. In coordinate space these are 144 operators. In addition there are terms with the field of the nucleus in the vertex, which follow from Eq.~(\ref{eq:HFW}) in the same way.

\paragraph*{Retardation.} In coordinate space the photon propagators $4\pi/k^2$, $4\pi/k^4$ and $4\pi/k^6$, multiplied by $\delta^{ij}-k^ik^j/k^2$, are $(r^2\delta^{ij}+r^ir^j)/2r^3$, $-(3r^2\delta^{ij}-r^ir^j)/8r$ and $r\,(5r^2\delta^{ij}-3r^ir^j)/144$. The powers of $H_0-E_0$ are written as commutators, for example $\vec j_1\cdot(H_0-E_0)^2\,\vec j_2=[\vec j_1,H_0]\cdot[H_0,\vec j_2]$.

\paragraph*{Seagull vertices.} For two transverse photons $a$ and $b$ the vertex of electron~1 is
\begin{equation}
\frac12\vec A_1^{\,2}+\frac i4(k_a-k_b)\,\sv_1\cdot(\vec A_a\times\vec A_b),
\label{eq:TT}
\end{equation}
where $\vec A_a$ and $\vec A_b$ are the parts of $\vec A_1$ due to the two photons, and $k>0$ for an absorbed photon. The first term is needed with its relativistic corrections and with the retardation; the second one is due to the electric field $-\partial_t\vec A$ and is needed to first order. For a Coulomb and a transverse photon the seagull vertex means that the current $\vec j_1$ is replaced by $\frac12\,\sv_1\times\nabla_1\frac1r$.

\paragraph*{Two photons without a seagull vertex.} If the photons overlap in time, the operator is the sum over the time orderings of the four currents with the weight $(4\pi)^2/4k_ak_b$ and with the product of the three energy denominators, expanded to first order in $H_0-E_0$. If they do not overlap, what remains after the subtraction of the iteration is, with $W_a=\vec j_1\cdot\vec j_2$ for the currents of the photon $a$,
\begin{equation}
\begin{aligned}
-&(4\pi)^2\!\int\!\frac{d^3k_a}{(2\pi)^3}\frac{d^3k_b}{(2\pi)^3}\bigg\{\frac{[W_b,H_0]W_a+W_b[H_0,W_a]}{8k_a^3k_b^3}\\
&+\frac{W_b\,[\,j_1^{\,i},[H_0,j_2^{\,i}]]_a+[\,j_1^{\,i},[H_0,j_2^{\,i}]]_b\,W_a}{4k_a^3k_b^3}\\
&+\frac{([\vec j_1,H_0]\cdot\vec j_2+[\vec j_2,H_0]\cdot\vec j_1)_b\,W_a}{2k_a^2k_b^4}+{\rm H.c.}\bigg\},
\end{aligned}
\label{eq:red}
\end{equation}
where ${\rm H.c.}$ refers to the last term, and the index $a$ or $b$ denotes the photon to which the currents belong. Each of the two parts diverges if the momentum of one photon goes to zero, but their sum does not.

\paragraph*{Coordinate space.} Table~\ref{tab:list} contains the sum of the operators due to the retardation in $H_{10}$ and to $H_{21}$, $H_{22}$, $H_{20}$ and $H_{32}$ for $r>0$ in three dimensions, as far as they depend on the spins and do not contain the field of the nucleus. Operators without spin do not contribute to the fine structure in first order. The list is given in the representation with the smallest number of operators, which differs from other ones by commutators with $H_0$. These do not change the energy.

\begin{table*}[t]
\caption{Spin-dependent operators of order $m\alpha^8$ between the electrons due to the retardation in $H_{10}$ and to $H_{21}$, $H_{22}$, $H_{20}$ and $H_{32}$. Each entry is the product of the coefficient $c$, of $r^{-N}$, and of the operator $O$. The momenta are ordered symmetrically: if $f$ denotes all functions of the coordinates, $f\,p^i$ stands for $\frac12\{f,p^i\}$, $f\,p^ip^j$ for $\frac14\{\{f,p^i\},p^j\}$, and so on. An asterisk means that the operator with the electrons 1 and 2 interchanged has to be added. The number of interactions is the number of powers of $e^2$.}
\label{tab:list}
\begin{ruledtabular}
\renewcommand{\arraystretch}{1.36}
\begin{tabular}{l@{\;\;}crrl@{\;\;}crrl@{\;\;}crr}
$O$ & & $N$ & $c$ & $O$ & & $N$ & $c$ & $O$ & & $N$ & $c$\\
\colrule
\multicolumn{4}{l}{\textit{One interaction, spin--orbit}} & \multicolumn{4}{l}{\textit{One interaction, spin--spin}} & \multicolumn{4}{l}{\textit{Two interactions}}\\
$\sv_1\!\cdot(\rv\times\pv_2)\,p_2^2$ & * & 5 & $-\frac34$ & $\sv_1\!\cdot\pv_1\;\sv_2\!\cdot\pv_2$ &  & 5 & $-\frac34$ & $\sv_1\!\cdot(\rv\times\pv_1)$ & * & 6 & $-\frac{43}{32}$\\
$\sv_1\!\cdot(\rv\times\pv_2)\,(\rv\cdot\pv_2)^2$ & * & 7 & $\frac{15}4$ & $\sv_1\!\cdot\pv_1\;\sv_2\!\cdot\rv\;\rv\cdot\pv_2$ & * & 7 & $\frac{15}8$ & $\sv_1\!\cdot(\rv\times\pv_2)$ & * & 6 & $\frac{53}{32}$\\
$\sv_1\!\cdot(\rv\times\pv_1)\,p_2^4$ & * & 3 & $-\frac3{32}$ & $\sv_1\!\cdot\pv_2\;\sv_2\!\cdot\rv\;\rv\cdot\pv_2$ & * & 7 & $\frac{15}8$ & $\sv_1\!\cdot(\pv_1\times\pv_2)\;\rv\cdot\pv_2$ & * & 4 & $\frac1{64}$\\
$\sv_1\!\cdot(\rv\times\pv_1)\,p_2^2\,(\rv\cdot\pv_2)^2$ & * & 5 & $\frac9{16}$ & $\sv_1\!\cdot\rv\;\sv_2\!\cdot\rv\;p_1^2$ & * & 7 & $\frac{15}{16}$ & $\sv_1\!\cdot(\rv\times\pv_1)\;\pv_1\cdot\pv_2$ & * & 4 & $-\frac{15}{32}$\\
$\sv_1\!\cdot(\rv\times\pv_1)\,(\rv\cdot\pv_2)^4$ & * & 7 & $-\frac{15}{32}$ & $\sv_1\!\cdot\rv\;\sv_2\!\cdot\rv\,(\rv\cdot\pv_1)^2$ & * & 9 & $-\frac{105}{16}$ & $\sv_1\!\cdot(\rv\times\pv_1)\,p_2^2$ & * & 4 & $-\frac14$\\
$\sv_1\!\cdot(\rv\times\pv_2)\,p_1^2\,p_2^2$ & * & 3 & $-\frac14$ & $\sv_1\!\cdot\sv_2\;p_1^2$ & * & 5 & $-\frac3{16}$ & $\sv_1\!\cdot(\rv\times\pv_1)\,(\rv\cdot\pv_2)^2$ & * & 6 & $\frac5{32}$\\
$\sv_1\!\cdot(\rv\times\pv_2)\,p_1^2\,(\rv\cdot\pv_2)^2$ & * & 5 & $\frac34$ & $\sv_1\!\cdot\sv_2\,(\rv\cdot\pv_1)^2$ & * & 7 & $\frac{15}{16}$ & $\sv_1\!\cdot(\rv\times\pv_2)\,p_1^2$ & * & 4 & $-\frac38$\\
$\sv_1\!\cdot(\rv\times\pv_2)\,p_2^4$ & * & 3 & $-\frac1{16}$ & $\sv_1\!\cdot\pv_1\;\sv_2\!\cdot\pv_1\;p_2^2$ & * & 3 & $-\frac3{16}$ & $\sv_1\!\cdot(\rv\times\pv_2)\;\pv_1\cdot\pv_2$ & * & 4 & $\frac{51}{64}$\\
$\sv_1\!\cdot(\rv\times\pv_2)\,p_2^2\,(\rv\cdot\pv_2)^2$ & * & 5 & $-\frac38$ & $\sv_1\!\cdot\pv_1\;\sv_2\!\cdot\pv_1\,(\rv\cdot\pv_2)^2$ & * & 5 & $\frac9{16}$ & $\sv_1\!\cdot(\rv\times\pv_2)\,p_2^2$ & * & 4 & $-\frac9{64}$\\
$\sv_1\!\cdot(\rv\times\pv_2)\,(\rv\cdot\pv_2)^4$ & * & 7 & $\frac{15}{16}$ & $\sv_1\!\cdot\pv_1\;\sv_2\!\cdot\pv_2\;p_1^2$ & * & 3 & $-\frac1{16}$ & $\sv_1\!\cdot(\rv\times\pv_2)\,(\rv\cdot\pv_2)^2$ & * & 6 & $-\frac{23}{32}$\\
\multicolumn{4}{l}{\textit{Three interactions}} & $\sv_1\!\cdot\pv_1\;\sv_2\!\cdot\pv_2\,(\rv\cdot\pv_1)^2$ & * & 5 & $-\frac9{16}$ & $\sv_1\!\cdot\rv\;\sv_2\!\cdot\rv$ &  & 8 & $\frac{21}4$\\
$\sv_1\!\cdot(\rv\times\pv_1)$ & * & 5 & $-\frac9{32}$ & $\sv_1\!\cdot\pv_1\;\sv_2\!\cdot\rv\;p_1^2\;\rv\cdot\pv_2$ & * & 5 & $\frac34$ & $\sv_1\!\cdot\sv_2$ &  & 6 & $-\frac{45}{16}$\\
$\sv_1\!\cdot(\rv\times\pv_2)$ & * & 5 & $-\frac{15}{64}$ & $\sv_1\!\cdot\pv_1\;\sv_2\!\cdot\rv\;p_2^2\;\rv\cdot\pv_2$ & * & 5 & $-\frac9{16}$ & $\sv_1\!\cdot\pv_1\;\sv_2\!\cdot\pv_1$ & * & 4 & $\frac{13}{128}$\\
$\sv_1\!\cdot\rv\;\sv_2\!\cdot\rv$ &  & 7 & $\frac{31}{64}$ & $\sv_1\!\cdot\pv_1\;\sv_2\!\cdot\rv\,(\rv\cdot\pv_2)^3$ & * & 7 & $\frac{15}{16}$ & $\sv_1\!\cdot\pv_1\;\sv_2\!\cdot\pv_2$ &  & 4 & $\frac7{128}$\\
$\sv_1\!\cdot\sv_2$ &  & 5 & $-\frac{11}{64}$ & $\sv_1\!\cdot\pv_2\;\sv_2\!\cdot\rv\;p_2^2\;\rv\cdot\pv_2$ & * & 5 & $\frac34$ & $\sv_1\!\cdot\pv_1\;\sv_2\!\cdot\rv\;\rv\cdot\pv_2$ & * & 6 & $-\frac3{16}$\\
 & & &  & $\sv_1\!\cdot\rv\;\sv_2\!\cdot\rv\;p_1^4$ & * & 5 & $\frac{15}{64}$ & $\sv_1\!\cdot\pv_2\;\sv_2\!\cdot\pv_1$ &  & 4 & $-\frac1{128}$\\
 & & &  & $\sv_1\!\cdot\rv\;\sv_2\!\cdot\rv\;p_1^2\,(\rv\cdot\pv_1)^2$ & * & 7 & $-\frac{15}{32}$ & $\sv_1\!\cdot\pv_2\;\sv_2\!\cdot\rv\;\rv\cdot\pv_2$ & * & 6 & $-\frac7{16}$\\
 & & &  & $\sv_1\!\cdot\rv\;\sv_2\!\cdot\rv\,(\rv\cdot\pv_1)^4$ & * & 9 & $-\frac{105}{64}$ & $\sv_1\!\cdot\rv\;\sv_2\!\cdot\rv\;p_1^2$ & * & 6 & $\frac{47}{64}$\\
 & & &  & $\sv_1\!\cdot\sv_2\;p_1^4$ & * & 3 & $\frac{11}{64}$ & $\sv_1\!\cdot\rv\;\sv_2\!\cdot\rv\;\pv_1\cdot\pv_2$ &  & 6 & $-\frac{51}{32}$\\
 & & &  & $\sv_1\!\cdot\sv_2\;p_1^2\,(\rv\cdot\pv_1)^2$ & * & 5 & $-\frac{21}{32}$ & $\sv_1\!\cdot\rv\;\sv_2\!\cdot\rv\,(\rv\cdot\pv_1)^2$ & * & 8 & $\frac{39}{16}$\\
 & & &  & $\sv_1\!\cdot\sv_2\,(\rv\cdot\pv_1)^4$ & * & 7 & $\frac{15}{64}$ & $\sv_1\!\cdot\sv_2\;p_1^2$ & * & 4 & $-\frac{55}{128}$\\
 & & &  &  & & &  & $\sv_1\!\cdot\sv_2\;\pv_1\cdot\pv_2$ &  & 4 & $\frac{55}{64}$\\
\end{tabular}
\end{ruledtabular}
\end{table*}

\paragraph*{Contact interactions.} In $d$ dimensions the spin--orbit interaction of Eq.~(\ref{eq:hard3}) contains the matrices $\sigma^{ij}=[\sigma^i,\sigma^j]/2i$ and the tensor interaction the traceless part of $\sigma_1^{ik}\sigma_2^{jk}$.

The one-loop corrections are calculated in the Feynman gauge with on-shell renormalization. Their part linear in the anomalous moment is infrared divergent; it is subtracted and contained in Eq.~(\ref{eq:aeex}).

The constants of the two-loop interaction~(\ref{eq:twoloop}) are
\begin{equation}
\begin{aligned}
0.3252&=F_1'+2F_2'+F_{\rm v}'+\tfrac{17}{18}-\tfrac1{15},\\
5.1653&=2\big(6F_1'+4F_2'+3F_{\rm v}'+\tfrac{79}{36}-\tfrac2{15}\big),\\
1.0313&=2F_1'+2F_2'+F_{\rm v}'+\tfrac{85}{72}-\tfrac1{15}.
\end{aligned}
\label{eq:slopes}
\end{equation}
Here $F_1'=0.469\,941$, $F_2'=-0.384\,713$ (without its pole in $\epsilon$) and $F_{\rm v}'=-41/162$ are the two-loop slopes of the form factors and of the vacuum polarization~\cite{JCP2005} in units of $(\alpha/\pi)^2$, and the fractions are due to the products of two one-loop terms.

%======================================================================

\end{document}